\pdfoutput=1
\documentclass{article} 
\usepackage{iclr2027_conference,times}

\usepackage{amsmath,amssymb,bm}
\usepackage{multirow}
\usepackage{amsmath}
\usepackage{sansmath}
\usepackage{xparse}
\usepackage{xspace}
\usepackage{tikz} 
\usepackage{hyperref}
\usepackage{booktabs}
\usepackage{url}
\usepackage{graphicx}
\usepackage{parskip} 
\usepackage{wrapfig}
\usepackage{float}
\usepackage{pifont}
\usepackage{amsthm}
\usepackage{mathtools}
\usepackage{enumitem}
\usepackage{placeins}
\usepackage{cancel}
\usepackage{subcaption}
\usepackage{algorithm}
\usepackage{algpseudocodex}
\usepackage[normalem]{ulem}

\usepackage[most]{tcolorbox}
\newif\ifSLIDES \SLIDESfalse
\usepackage{macros-ABS-all}
\input{macros-tmp.sty}
\usetikzlibrary{arrows.meta, positioning}
\usetikzlibrary{arrows.meta,calc,positioning}

\title{AlphaSurf: On-the-Fly Surface Computations for Protein Representation Learning}

\author{
Victor Gertner\textsuperscript{1,2,3},~
Frédéric Cazals\textsuperscript{4,$\dagger$},~
Vincent Mallet\textsuperscript{1,2,3,$\dagger$}\\
\textsuperscript{1}Mines Paris, PSL Research University, CBIO, Paris, France \\
\textsuperscript{2}Institut Curie, PSL Research University, Paris, France \\
\textsuperscript{3}INSERM, U1331, Paris, France \\
\textsuperscript{4}Centre Inria at Université Côte d'Azur, France \\[0.5em]
\textsuperscript{$\dagger$}Equal supervision \\[0.5em]
\texttt{vincent.mallet@minesparis.psl.eu; frederic.cazals@inria.fr}
}

\iclrfinalcopy  

\begin{document}

\maketitle
\lhead{Preprint}  

\begin{abstract}
Learning from protein surfaces is a powerful paradigm comprising two
stages: constructing a geometric representation and learning from it.
Triangulated  molecular surfaces have played a central role
in the former, enabling strong predictive performance at the cost of
computationally demanding preprocessing.
To remove this bottleneck, we introduce AlphaSurf, a simplicial
complex proxy for molecular surfaces derived from the boundary of the $\alpha$-complex.
Our proxy is optimal in size and computational time, while preserving the essential geometric and
semantic information.
AlphaSurf integrates on-the-fly computation of tufted complexes with a learning pipeline. It effectively shifts the computational bottleneck from geometric preprocessing to learning, without
compromising predictive performance.
We illustrate this efficiency with new opportunities for protein surface
encoders, including large-scale learning, learning from molecular
dynamics trajectories, and on-the-fly data augmentation.
The code is available at
\url{https://github.com/VictorGtn/AlphaSurf}
\end{abstract}

\section{Introduction}
\subsection{Machine Learning on Protein Surfaces}
\label{sec:learning}

Learning on surfaces has emerged as a subfield of geometric deep learning with computer vision applications \citep{bruna2013spectral,masci2015geodesic, bronstein2017geometric, sharp2022diffusionnet}. MaSIF \citep{gainza2020deciphering} pioneered the application of such methods to molecules, extracting patches from MSMS triangulations. It was followed by several others directly using the whole triangulation along with coarsening \citep{mylonas2021deepsurf,riahi2023surface, wang2023learning, banerjee2025pi}. Other approaches relied on points sampled on the surface \citep{s3f, wu2024surfacevqmae}, following the sampling method of \cite{sverrisson2021fast}.

Using surface meshes in isolation disregards important protein features and often results in underwhelming performance \citep{atomsurf}. However, combining surface encoders with other modalities, such as geometric graphs, results in powerful embeddings \citep{somnathMultiscaleRepresentationLearning2021, atomsurf,s3f}. Surface-based models have been successfully used for protein design \citep{li2025ds, wuSurfDesignEffectiveProtein2026} and protein--protein docking \citep{sverrissonDiffmasifSurfacebasedProteinprotein2023}, as well as to predict solubility \citep{qian2025pro4s}, driver mutations \citep{zhou2025multiallodriver}, binding sites \citep{wuDecipheringFingerprints3D2026}, and small-molecule binding \citep{caoSurfDockSurfaceinformedDiffusion2025}.

All the aforementioned methods rely on surface triangulations. However, once the combinatorial structure of the protein surface is computed, triangulation is a costly extra step resulting in large meshes. These meshes are heavy on disk and slow to process, creating a practical barrier to entry for surface-based learning frameworks. To see how this step can be bypassed, we provide a primer on molecular surfaces and their computation.

\begin{figure}[ht]
\centering
\includegraphics[width=\linewidth]{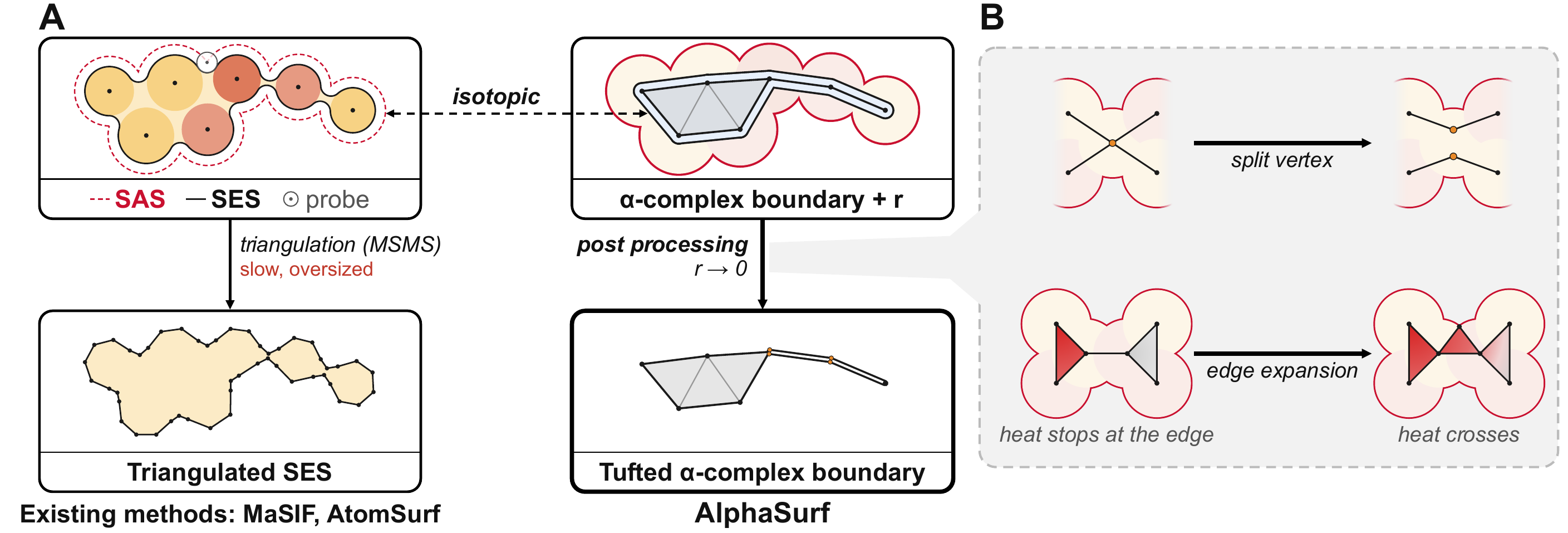}
    \caption{{\bf AlphaSurf skips the triangulation of the molecular surface.} {\bf (A)} Existing surface learning methods (MaSIF, AtomSurf) triangulate the SES, typically with MSMS, which is slow and yields large meshes. AlphaSurf works directly on the boundary of the $\alpha$-complex of the atomic balls. A small offset of this boundary is isotopic to the boundary of the union of balls, i.e.\ the SAS (Theorem~\ref{thm:isotopy}).
    {\bf (B)} Our two post-processing operations restore the surface connectivity of the offset on the complex itself ($r \to 0$): vertices shared by disconnected patches are split \textit{(top)}, and singular edges are expanded into triangles to let heat diffuse across them \textit{(bottom)}.}
    \label{fig:pipeline}
\end{figure}

\subsection{Molecular Surfaces and Their Computation}
\label{sec:surfaces}

Various protein surfaces have been developed in the last four decades, following their initial introduction in \citet{connolly1983}. They represent a foundational tool for visualization \citep{delano2002pymol} and geometry processing \citep{gerstein2002protein}. The use of protein surfaces within a learning pipeline was pioneered by MaSIF \citep{gainza2020deciphering} and followed by numerous methods achieving state-of-the-art performance.

Modeling atoms as intersecting spheres of different radii, the most natural molecular surface is the \textbf{outer boundary of the union of balls} \citep{gavezzotti2007molecular}. This boundary consists of spherical caps around atoms, and their intersections: circle arcs between two spheres and points between three. This set of primitives is termed the {\em combinatorial structure} of the boundary of the union.

This outer boundary defines the van der Waals surface when using van der Waals radii, which are obtained from half the pairwise distance between atoms in organic molecules~\citep{gavezzotti2007molecular}. Given the importance of water solvent \citep{lee1971interpretation}, the \textbf{Solvent Accessible Surface (SAS)} is defined as the boundary of the union of the atomic balls, enlarged by the radius of a water probe \citep{gerstein1995volume,gerstein2002protein}, taken as $r_w=1.4$~\AA{} in general.

Another classical surface is obtained by rolling a water probe on the atoms \citep{connolly1983}. Known as Connolly's surface, molecular surface, or \textbf{Solvent-Excluded Surface (\textbf{SES})}, it consists of spherical caps (resp. toroidal and spherical concave) patches contributed by the probe in contact with one (resp. two and three) atoms. This surface has the advantage of being smooth: a tangent plane exists everywhere.

Finally, \textbf{triangulated molecular surfaces} are often used for visualization purposes. Such meshes are delivered, for example, by MSMS \citep{sanner1995fast} and are widely used in tools such as PyMOL \citep{delano2002pymol}. 
\medskip

Two main strategies exist to compute the combinatorial structure of the boundary of the union of balls. 
The first one leverages a generic mathematical object called the \textbf{$\alpha$-complex} $\Kalpha$ \citep{edelsbrunner1996triangulation}, described in detail in Section \ref{sec:alpha_comp}. The complexity of computing the $\alpha$-complex is $O(n\log n + k)$, with $k$ the number of simplices, empirically equal to $O(n\log n)$ for proteins \citep{cazals2011computing}. A numerically robust implementation is provided by the Computational Geometry Algorithms Library \citep{cgal}.

The second approach leverages geometric properties of atoms: their radii are comparable, and interatomic distances are bounded from below due to repulsion forces. Under these assumptions, the number of edges and faces of the molecular surface is linear in the number of spheres and can be found in $O(n\log n)$~\citep{halperin1994spheres}. This property is exploited by the MSMS program \citep{sanner1995fast,sanner1996reduced} using an iterative algorithm to compute the surface of interest (SAS or SES). The encoding of this surface relies on the {\em reduced surface} data structure, involving the simplices of the $\alpha$-complex coding 
the combinatorial structure of the surface~\cite{sanner1996reduced} (details in Appendix~\ref{sup:sec:math}).

Once equipped with the boundary of the union of balls, several methods exist to obtain a triangular mesh of the surface. MSMS discretizes circle arcs into segments, computes constrained meshes with those segments on each patch, and stitches the results into a single mesh. In contrast, EDTSurf \citep{xu2009generating} and NanoShaper \citep{decherchi2013general} project the level-set specification of the target SAS or SES onto a regular grid. To do so, EDTSurf uses the Euclidean distance transform, while NanoShaper relies on ray casting. Both methods then extract triangular meshes using the marching cubes algorithm, so the grid resolution introduces a geometry-cost trade-off that can affect the resulting shape and mesh complexity.

The use of protein triangular meshes for protein representation learning has been pioneered by MaSIF \citep{gainza2020deciphering}, incurring high computational cost. To limit this burden, point clouds sampled on the surface with approximate normals have also been proposed as a surface proxy (dMaSIF; \citealt{sverrisson2021fast}), as well as coarsened triangular meshes in AtomSurf \citep{atomsurf}. In this paper, we propose to directly extract a coarse mesh from the $\alpha$-complex for learning applications. The different molecular representations, their computation, and their use in machine learning pipelines are illustrated in Supplementary Figure \ref{sup:fig:pipeline}.

\subsection{Contributions}

We argue that the widespread use of triangulated molecular surfaces has no foundational basis and stems only from the adoption of MSMS as the default tool to build surfaces. Since these surfaces are fully characterized by the center and radius of their atoms, along with their connectivity in the $\alpha$-complex, we aim to build a proxy mesh amenable to learning from the boundary of the $\alpha$-complex. This motivates our contributions:

\begin{itemize}
\item We mathematically establish the relationship between the SAS and the boundary of the $\alpha$-complex.
\item We propose AlphaSurf, a simplicial complex proxy for molecular surfaces that leverages this relationship.
\item We show that our representation sustains state-of-the-art performance on known applications, without a bottleneck from surface computations.
\item We showcase novel use cases for protein surface encoders, including learning at scale, learning on molecular
dynamics, and data augmentation on-the-fly.
\end{itemize}


\section{AlphaSurf: Rapid Surface Representations Using \texorpdfstring{$\alpha$}{α}-Complexes}
\label{sec:mesh_extraction}

\subsection{Mathematical Background on \texorpdfstring{$\alpha$}{α}-Complexes}
\label{sec:alpha_comp}

A $k$-simplex is defined as the convex hull of $k+1$ affinely independent points. In $\Rd{3}$, a 0-simplex is a point, a 1-simplex a segment, a 2-simplex a triangle, and a 3-simplex a tetrahedron. A face of a simplex is a simplex of smaller dimension defined by a strict subset of its vertices, and one defines a coface similarly. A simplicial complex is a collection of simplices such that the intersection of any two simplices is either empty or a face of each.

For a set of balls $\{B_i(x_i, r_i)\}$, the power distance $\powerdist{x, B_i} = \vvnorm{x-x_i}{2} - r_i^2$ induces a \textit{power diagram} with cells $\vorregion{i} = \{x \mid \powerdist{x, B_i} \le \powerdist{x, B_j}, \forall j\}$, generalizing the Euclidean Voronoi diagram.
Intersections between these regions define the so-called {\em regular triangulation} $\mathcal{K}_{\infty}$, a simplicial complex generalizing the usual Delaunay triangulation for balls. Indeed, two, three, and four incident power regions define an edge, a triangle, and a tetrahedron, respectively, in the regular triangulation. Remarkably, both diagrams are invariant upon considering the set of enlarged balls $\calS_{\alpha} = \{ B_i(x_i, \sqrt{r_i^2+\alpha}) \}_{i=1,\dots,n}$ for $\alpha \geq 0$. This invariance enables defining the {\em restriction of a ball} as $\ballrestriction{i,\alpha} = \vorregion{i} \cap B_{i,\alpha}$.
The \textbf{$\alpha$-complex}, denoted $\Kalpha$, is the subcomplex of $\mathcal{K}_{\infty}$ that contains all simplices $\Delta \in \mathcal{K}_{\infty}$ such that $\bigcap_{j\ \text{vertex of } \Delta}\ballrestriction{j,\alpha} \neq \emptyset.$ Note that growing $\alpha$ results in larger restrictions, hence more simplices. For $\alpha$ large enough, $\Kalpha$ therefore matches the regular triangulation.

\begin{figure}[htbp]
    \centering
    \includegraphics[width=0.7\linewidth]{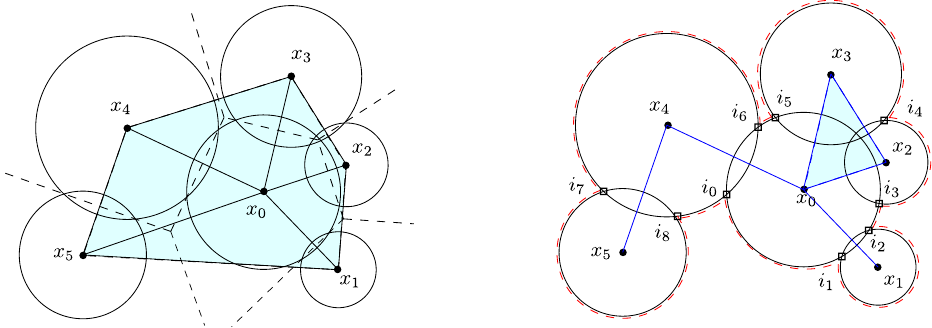}
    \caption{{\bf 2D illustration of the $\alpha$-complex and the boundary of a union of balls.} (Left) Regular triangulation of six balls (vertices, edges, cyan triangles), and the corresponding power diagram. (Right) Corresponding complex $\mathcal{K}_0$ (vertices, blue edges, cyan triangle), and boundary of the union of balls (red circle arcs). The ball centered at $x_0$ contributes three circle arcs---vertex $x_0$ is a regular 0-simplex in $\mathcal{K}_0$. The singular 1-simplex $(x_4, x_5)$ contributes the two intersection points $i_7$ and $i_8$ on the boundary.}
    \label{fig:acomp}
\end{figure}

Geometrically, the union of simplices in $\Kalpha$ forms an underlying polyhedron known as the $\alpha$-shape $|\Kalpha| \subset \Rd{d}$. In $\Rd{3}$, all tetrahedra in $\Kalpha$ are classified as \textit{interior}. For a lower-dimensional simplex $\Delta \in \Kalpha$, $\Delta$ is interior if all its cofaces in $\Kalpha{\infty}$ belong to $\Kalpha$ (no coface removed around it) and $\Delta$ is not on the convex hull boundary. Otherwise, $\Delta$ lies on the \textit{topological boundary} $\partial |\Kalpha|$, which is itself a complex. There, it is classified as \textit{regular} if it has at least one coface in $\Kalpha$, and \textit{singular} otherwise. These concepts are illustrated in the 2D case in Figure \ref{fig:acomp}.

\subsection{Molecular Surfaces and \texorpdfstring{$\alpha$}{alpha}-Complexes}
\label{sec:boundary}

On proteins, $\alpha$-complexes determine atomic packing \citep{gerstein2002protein} and interface \citep{janin2008quaternary,cazals2010modeling} properties. They also have a tight link with molecular surfaces. For example, the SAS surface only involves atoms from $\partial|\Kalpha{0}|$ for the set of balls $\calS = \{ B_i(x_i, r_i+r_w)\}_{i=1,\dots,n}$, and three spheres intersecting on the surface will have a corresponding triangle in the boundary. A similar combinatorial structure, known as the reduced surface \citep{sanner1996reduced}, underpins the creation of the SES. For a more detailed discussion of the link between the $\alpha$-complex and surfaces, see Appendix~\ref{sup:sec:math}. In this paper, we focus on the link between $\partial|\Kalpha{0}|$ and the SAS, and therefore set $\alpha=0$.

Despite involving a simplicial complex comprising triangles, $\partial|\Kalpha{0}|$ is not equivalent to the SAS. First, its vertices are atoms, which constitutes a spatial offset compared to the SAS or SES. More importantly, it is not a 2D mesh and thus cannot be isotopic to the SAS nor be used directly in machine learning pipelines. For instance, a single atom is a full sphere in the SAS, but an isolated point in $\partial|\Kalpha{0}|$. 

In what follows, we aim to precisely establish \textit{all such defects}. To do so, we use an intermediary object called the proper $r$-offset, which denotes the regularized boundary of the Minkowski sum, $\Koffset = \partial(|\mathcal{K}_0| \oplus \bar{B}_r(0))$. This object helps us understand how topological properties vanish when $r \to 0$. First, we establish that $\Koffset$ can be continuously deformed (without tearing or self-intersecting) into the SAS. Formally,

\begin{theorem}
\label{thm:isotopy}
There exists $r_0 > 0$ such that for any $r \in \left] 0, r_0 \right]$, a proper $r$-offset $\Koffset$ of the $\alpha$-shape $|\Kalpha{0}|$ is isotopic to the boundary of the union of balls $\partial \cup_i S_i$.
\end{theorem}

The proof, provided in Appendix \ref{sup:sec:isotopy}, uses an intermediate surface $\sesurf[r_s]$(SAS) defined as the SES with probe radius $r_s$, of the SAS. We show that both the SAS and $\Koffset$ are isotopic to $\sesurf[r_s]$(SAS). Both isotopies are constructed by defining a partition of the volume where each cell is centered on an atom or a probe center.

\begin{corollary}
\label{cor:preserved}
The SAS surface and $\Koffset$ are homeomorphic: they have the
same number of connected components and the same genus on each component.
\end{corollary}

\paragraph{From the Proper Offset to the $\alpha$-Complex.}
\label{par:eps}

As $r \to 0$, the 2-manifold $\Koffset$ collapses onto the polyhedral boundary of $|\Kalpha{0}|$. While this limit is the natural piecewise-linear candidate for a triangulated molecular mesh, it fails to be a topological 2-manifold at specific degenerate configurations. These defects fall into an exhaustive classification established in Appendix~\ref{sup:sec:link-analysis}:
\begin{enumerate}[itemsep=-2pt, topsep=-4pt]
    \item Singular triangles, enclosed in $\Koffset$ by two distinct sheets separated by $2r$; as $r \to 0$, both sheets collapse onto a single unoriented triangle.
    \item Singular dangling edges, incident to zero triangles, where the cylindrical offset boundary collapses into a 1-dimensional segment.
    \item Finned edges shared by more than two triangles.
    \item Pinch vertices that bridge two connected components through an annulus in the offset.
    \item Vertices whose boundary neighborhood decomposes into multiple disconnected patches.
\end{enumerate}

\subsection{AlphaSurf: A Simplified Representation for Molecular Surfaces}
\label{sec:mesh_building}

Having fully characterized the differences between the SAS and the boundary $\partial|\Kalpha{0}|$, we aim to perform local operations to mitigate those defects. 
We propose AlphaSurf, a simplified representation of molecular surfaces amenable to learning.
We first build the $\alpha$-complex of the atomic balls using CGAL \citep{cgal} and select its regular and singular simplices
contributing to $\partial|\Kalpha{0}|$.

We now analyze the topological defects of the boundary in light of the learning approaches we aim to use, which rely on heat diffusion using the cotan Laplace--Beltrami operator (LBO) \citep{sharp2022diffusionnet}. Defects 1, 3, and 4 collapse the diffusion of distinct surface patches since the cotan LBO construction sums its adjacent contributions. However, those defects only create local shortcuts, distorting heat diffusion without preventing it. We consider those acceptable in a machine learning setting.

Singular edges (defect 2) have a limited impact in most cases (e.g., the tip of a side-chain). Occasionally, they bridge two connected components and hence this defect can prevent diffusion across these components. They can be handled by \textbf{locally expanding the edge into a triangle} so that heat propagates along the singular edge (Figure~\ref{fig:pipeline}B, bottom). Illustrations and comparison with alternative treatments are discussed in Appendix~\ref{sup:sec:wires}.

The last one, defect 5, occurs when an atom contributes multiple disconnected spherical patches to the boundary of the union of balls. In the $\alpha$-complex, these are associated with the same vertex, artificially connecting those disconnected SAS patches in our simplicial complex and potentially creating major shortcuts through the protein. This happens relatively frequently and leads to strong disruptions of the heat diffusion.

To restore the right connectivity, we introduce as many copies of the atom-centered vertex as there are disconnected patches and connect each copy with its neighbors based on the boundaries of each patch (see Figure~\ref{fig:pipeline}B, top, and Supplementary Figure~\ref{fig:tufting_schematic}). The resulting vertices remain geometrically coincident but are combinatorially distinct, restoring the connectivity of the union-of-balls boundary without altering its geometry.
We call this process \emph{\textbf{tufting}} in reference to \citet{sharp_laplacian_2020} and detail its steps in Algorithm~\ref{alg:tufting}.
Note that tufting fixes some defects of types 1, 2, and 3 (empirically 95\% of singular triangles and 97\% of finned edges). The impact of this step is investigated in Appendices \ref{sup:sec:Tufting} and \ref{sup:sec:tufting-ablation}.
Abusing terminology, from now on, our simplicial complex is simply referred to as the AlphaSurf mesh.

Our last step is to remove internal cavities that are not solvent-exposed. To do so, we consider the exterior three-dimensional cells of the weighted regular triangulation and connect two such cells when they share an exterior facet. The connected component containing the infinite cells defines the solvent-connected exterior. Finite exterior-cell components that cannot reach infinity are therefore excluded as enclosed cavities. The surface facets are the interfaces between this infinity-connected exterior component and the remaining cells, together with singular facets between two infinity-connected exterior cells. This is illustrated on the left of Supplementary Figure~\ref{fig:outer_layer_connectivity}.

\subsection{Empirical Validation}
\label{sec:surface_validity}
\paragraph{Efficiency and Usability.}

To test AlphaSurf, we compute protein surfaces on monomers of the large-scale PINDER dataset \citep{kovtun2024pinder} (details in Appendix \ref{sup:sec:pinder_filtering}). We compare our method to MSMS, the most popular protein meshing tool, and to the faster and more recent EDTSurf and NanoShaper (v2). Those tools were developed for large complex visualization and were not optimized for on-the-fly processing for learning. 

We evaluate the computational cost and geometric validity of the resulting surfaces. Moreover, modern surface encoders (e.g., DiffusionNet, \citealt{sharp2022diffusionnet}; PoissonNet, \citealt{maesumi2025poissonnet}) rely on spectral methods, requiring meshes with a single connected component. Thus, in learning pipelines, all but the largest connected component are discarded. We define a protein surface mesh to be \textit{usable at $x$\%} when the discarded vertices represent at most $x$\% of the original ones. The usability at different cutoffs can be found in Supplementary Figure \ref{sup:fig:sweep_summary_ml}, and we use 1\% in what follows.

\begin{figure}[htpb]
    \centering
    \includegraphics[width=\textwidth]{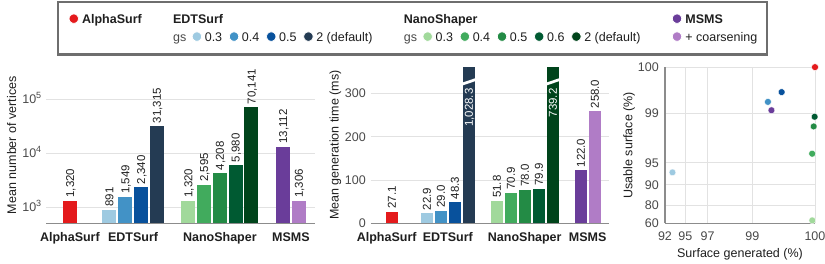}
    \caption{{\bf Efficiency, surface size, and usability of the different
    molecular surface-generation methods on the PINDER dataset.}}
    \label{fig:surface_generation_analysis}
\end{figure}

Figure \ref{fig:surface_generation_analysis} shows that AlphaSurf is significantly faster and coarser than existing tools under their recommended setup (27 ms vs 258 ms for coarsened MSMS at a matched $\sim$1,300 vertices; uncoarsened MSMS takes 122 ms and yields $\sim$13,000 vertices), without any parameter tuning. To reach a similar number of vertices, AtomSurf coarsens MSMS meshes, worsening surface creation time. By substantially reducing the grid scale (grid points per \AA{}) of NanoShaper and EDTSurf, we can obtain coarser meshes competitive with AlphaSurf in size and computing time. Representative examples of the generated meshes are provided in Appendix \ref{sup:sec:meshes}. Note that these aggressive low-resolution settings lie outside the regimes in which these methods were originally evaluated.

Tractability gains come at a price for these methods. To reach competitive runtime, NanoShaper must be used with a grid scale of 0.3, resulting in fragmented surfaces and less than 70\% usable meshes, whereas AlphaSurf produces 100\% usable meshes. Despite retaining 99\% usability at a grid scale of 0.4, EDTSurf yields oversmoothed meshes (see Appendices~\ref{sup:sec:meshes} and \ref{sup:sec:distribs} for visual and geometric comparisons, and Appendix~\ref{sup:sec:pinderval} for usability across thresholds). Altogether, AlphaSurf displays favorable properties for ultra-fast, coarse protein surface meshing.

\paragraph{Heat Diffusion on Coarse Meshes.}
Surface learning models propagate features through heat diffusion on meshes. Having assessed the efficiency and overall usability of those meshes, we now ask whether coarse meshes keep the diffusion faithful. Recall that our surfaces have an offset since they directly use atoms as vertices.

\begin{figure}[h]
    \centering
    \includegraphics[width=\linewidth]{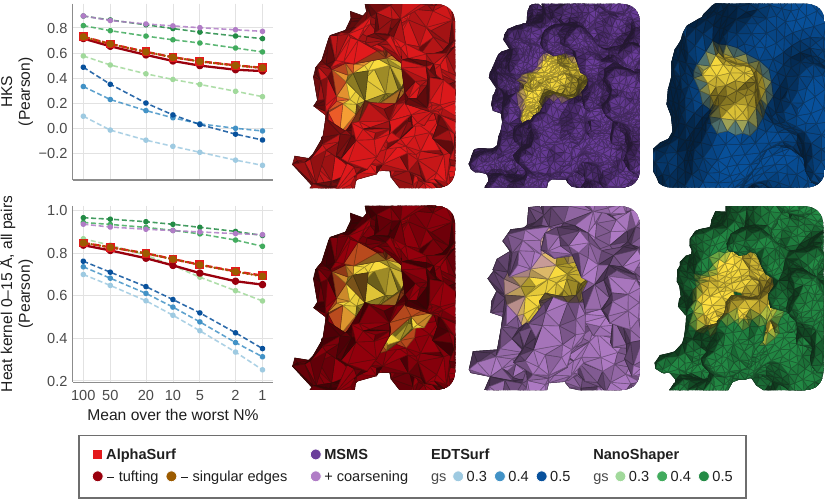}
    \caption{{\bf Faithfulness of heat diffusion on coarse meshes, relative to the full-resolution MSMS surface.}
\textit{Left:} Pearson correlation with the reference of the heat kernel signature (top) and of the heat kernel $K_t(i,j)$ at $t=10$ for pairs closer than 15\,\AA{} (bottom), averaged over the worst $N\%$ of proteins.
\textit{Right:} heat kernel from a source in a binding pocket on each mesh, colored as in the legend (top row: AlphaSurf, MSMS, EDTSurf gs $=0.5$; bottom row: AlphaSurf without tufting, MSMS + coarsening, NanoShaper gs $=0.5$), where gs denotes the grid scale.}
    \label{fig:heat}
\end{figure}

In Figure \ref{fig:heat}, we compare heat diffusion on each mesh to a full-resolution MSMS reference, using both the heat kernel signature (HKS, as in DiffusionNet) and kernel values $K_t(i,j)$ between points sampled on the reference. We use $t=10$, after matching each method's mean surface area to the reference, and we consider pairs of points separated by less than $15$~\AA{} based on the decay of the kernel (Supplementary Figure~\ref{fig:kernel_profile}). We additionally plot the results of diffusion for the different methods.

AlphaSurf is more faithful than NanoShaper at grid scale $0.3$ and than EDTSurf. Only larger meshes, or coarsened MSMS (which is decimated from the reference itself), do better. Tufting prevents diffusion from leaking across disconnected sheets and improves the worst cases. NanoShaper also suffers from leaking. Handling singular edges has a limited impact, investigated in Appendix \ref{sup:sec:wires}. Overall, despite their offset and coarse resolutions, our meshes empirically allow faithful heat diffusion.

\section{Learning on AlphaSurf Meshes}
\label{sec:learning-alphasurf}

In this section, we first show that the coarse meshes produced by AlphaSurf are sufficient to retain state-of-the-art performance of surface-based approaches on existing tasks (Section \ref{sec:sota}). We then scale to use cases previously unreachable for surface-based methods (learning on dynamics and with data augmentation) in Section \ref{sec:new_usecases}.

We follow the setup of AtomSurf \citep{atomsurf}. The model combines ProNet \citep{pronet} (a residue-level protein graph encoder) with DiffusionNet \citep{sharp2022diffusionnet} (a surface encoder), blended with bidirectional communication between the graph and surface representations. Input features and hyperparameters are retained without modification, except for the surface mesh used. We include details for each task setup in Appendix \ref{sup:sec:hyperparams}.

For learning applications, it should be noted that extra preprocessing steps are needed on the triangular meshes, such as computing Laplace--Beltrami operator eigenvectors. The timing of these steps is broken down in Appendix \ref{sup:sec:preprocessing_timings}. Below, we report the amortized processing throughput on twenty CPUs and compare it to the training loop GPU processing time.

\subsection{AlphaSurf Retains State-of-the-Art Performance}
\label{sec:sota}

\begin{figure}[htbp]
    \centering
    \includegraphics[width=\linewidth]{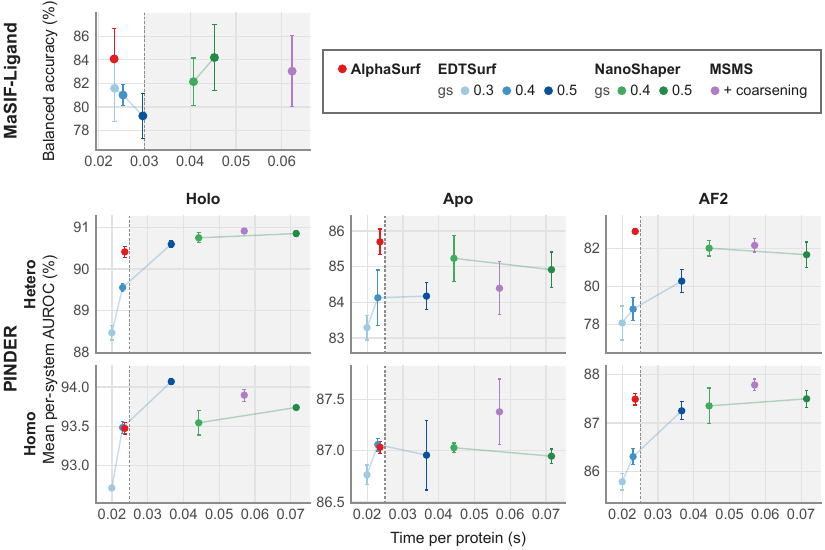}
    \caption{
{\bf MaSIF-Ligand and Pinder-Pair predictive performance versus input-construction throughput for the evaluated molecular surface representations.}
 Vertical line = model training throughput per protein.}
    \label{fig:masif_pinder_performance_throughput}
\end{figure}

\paragraph{MaSIF-Ligand.}
We first evaluate different surfaces on the MaSIF-Ligand task (2k pockets). An analysis of the resulting surfaces on this dataset, similar to Section \ref{sec:surface_validity}, is available in Appendix \ref{sup:sec:masif_ligand_validity}. The objective of the task is to classify binding pockets according to their binder among seven possible cofactors. We report the performance of different meshes in Figure \ref{fig:masif_pinder_performance_throughput}, presented as balanced accuracy (the average of per-class recall) as a function of throughput. Shaded areas indicate that data preparation exceeds processing time. AlphaSurf, NanoShaper, and MSMS obtain similar performance, with EDTSurf lagging 2 to 5 points behind. MSMS is far too slow for on-the-fly preprocessing. 

\paragraph{Pinder-Pair.}
We then evaluate surface representations on the Pinder-Pair task (42k holo training dimers) introduced in AtomSurf. Given the individual monomers of a protein dimer, the task consists of predicting which pairs of residues are closer than $5$~\AA{} in the bound complex. We use the same throughput-performance analysis as above. We split performance as a function of the nature of the dimers (homo or hetero), as well as the nature of monomers by increasing difficulty: holo, apo, and AF2-predicted.

AlphaSurf and EDTSurf are the only representations fast enough to be generated on-the-fly on this task. Yet, AlphaSurf is on par with surfaces that are two to three times slower: it is the best representation overall on Apo-Hetero and AF2-Hetero, ahead of MSMS. At comparable throughput, it outperforms EDTSurf.

\subsection{AlphaSurf Unlocks New Use Cases}
\label{sec:new_usecases}

\paragraph{Large-Scale Tasks.}

S3F \citep{s3f} proposed a surface-based method for the mutation stability task, and showed that encoding the surface improved their performance compared to their S2F method. To encode their surface, they generate a surface point cloud with dMaSIF. They pretrain a structure encoder on a demasking objective on a large training set, and score amino-acid substitutions with predicted logits. They validate their predictions by comparing to deep mutational scanning experiment results on the ProteinGym benchmark, covering over 2.4M mutations in 217 assays.

We propose to replace their point cloud generation with a point cloud derived from the $\alpha$-complex while strictly preserving all other aspects. Because of its stochastic nature, dMaSIF requires numerous vertices, and spectral feature computation becomes a bottleneck. In practice, S3F precomputed these operators, resulting in millions of files and terabytes of data. AlphaSurf obtains similar performance using far fewer points, resulting in roughly 80 times faster, on-the-fly data generation.

\begin{table}[htbp]
\centering
\small
\begin{tabular}{@{}lcccc@{}}
\toprule
\textbf{Method} & \textbf{Spearman correlation} & \textbf{\# Vertices} & \textbf{Surface generation} & \textbf{Forward + backward} \\
\midrule
S3F          & 0.470 & 4,136        & 424           & 56.5 \\
$\alpha$-S3F & 0.474 & \textbf{563} & \textbf{5.2}  & \textbf{23.8} \\
\bottomrule
\end{tabular}
\caption{ProteinGym Spearman correlation, then average number of surface vertices and surface generation + featurization time per protein on the CATH pretraining set (20 workers, one H100), and forward + backward time (batch size 8). Times are in ms per protein.}
\label{tab:s3f_alphasurf}
\end{table}

\begin{figure}[htbp]
    \centering
    \includegraphics[width=\linewidth]{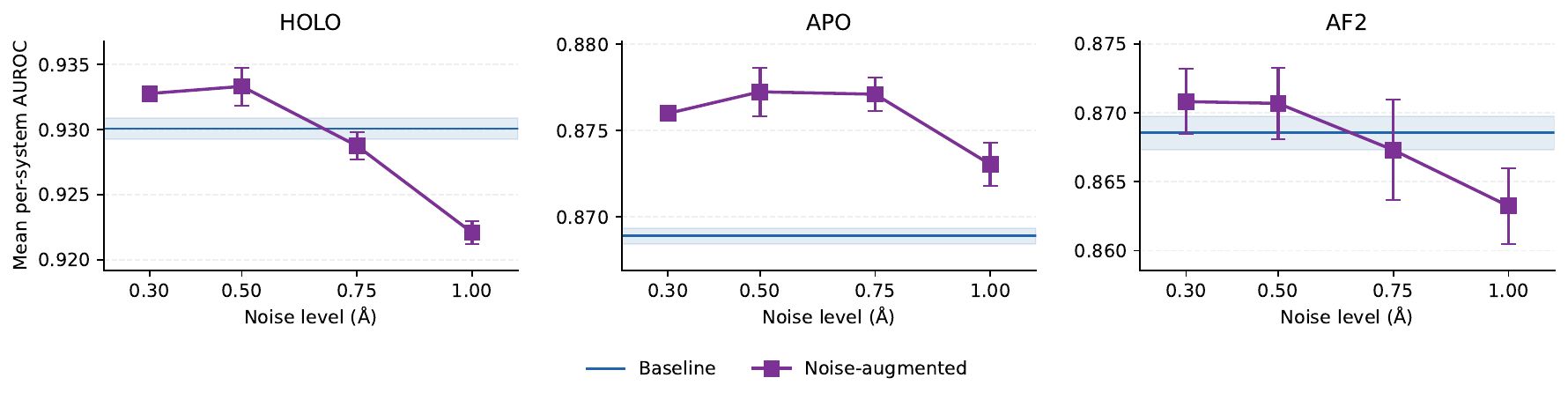}
    \caption{{\bf Coordinate-noise augmentation on Pinder-Pair.} Training with coordinate noise (purple) against the unaugmented AlphaSurf baseline (blue, mean $\pm$ std over three seeds).}
    \label{fig:noising}
\end{figure}

\paragraph{Data Augmentation.} On-the-fly preprocessing significantly facilitates adoption by avoiding a separate preprocessing step and saving gigabytes of precomputed operators to disk. Beyond moderate-size datasets, we also propose use cases where precomputation is not tractable. First, we consider data augmentation, in the form of light noising of the input coordinates. Such augmentation is common practice in geometric graph learning pipelines. For instance, our graph encoder (ProNet) uses Gaussian noise of scale 0.5~\AA{} in its original paper.
We inject noise into protein coordinates before computing the surface. We perform our experiment on the PINDER dataset, and report our results in Figure \ref{fig:noising}. A noise level of 0.5~\AA{} performs best on Holo and Apo, improving AUROC by 0.3, 0.8, and 0.2 points on Holo, Apo, and AF2, respectively. The larger gain on Apo indicates enhanced generalization to unbound structures.

\paragraph{Learning on Dynamics.} Beyond learning on static protein structures, the next frontier lies in taking the dynamics of proteins into account. The MISATO \citep{siebenmorgenMISATOMachineLearning2024} dataset contains 15k short molecular dynamics (MD) simulations of protein-ligand complexes starting from the holo conformation, each containing 100 MD frames. \citet{boosting_static_dynamic_fusion} defined a binding-site prediction task that aims to predict residues within 10~\AA{} of the ligand in the holo structure.

We train a model taking a single conformation as input by randomly sampling a frame at every epoch. This can be seen as another data augmentation strategy, exposing the model to alternative conformations rather than artificial coordinate noise. We compare to a model trained only on holo conformations. Both models are tested on holo conformations.
We compare to the best model reported by \citet{portal2026distodyn} (R-EGNN, distance + distogram edges); AUROC and AUPRC are not reported. We present the results in Table \ref{tab:misato_frame_sampling}.

\begin{table}[htbp]
    \centering
    \small
    \begin{tabular}{llccc}
        \toprule
        \textbf{Surface} & \textbf{Training} & \textbf{F1} & \textbf{AUROC} & \textbf{AUPRC} \\
        \midrule
        DistoDyn$^\dagger$ & -- & $46.4\%$ & -- & -- \\
        \midrule
        \multirow{2}{*}{EDTSurf gs $=0.4$}
            & Holo conformations & $45.6 \pm 0.8\%$ & $84.1 \pm 0.3\%$ & $43.0 \pm 1.0\%$ \\
            & Random frames & $47.0 \pm 1.0\%$ & $84.6 \pm 0.6\%$ & $46.2 \pm 0.7\%$ \\
        \midrule
        \multirow{2}{*}{AlphaSurf}
            & Holo conformations & $51.6 \pm 0.6\%$ & $87.4 \pm 0.5\%$ & $51.3 \pm 0.6\%$ \\
            & Random frames & $\boldsymbol{53.8 \pm 0.2\%}$ & $\boldsymbol{87.8 \pm 0.2\%}$ & $\boldsymbol{55.0 \pm 0.5\%}$ \\
        \bottomrule
    \end{tabular}
    \caption{Binding-site prediction performance on the MISATO dataset.}
    \vspace{-0.2cm}
    \label{tab:misato_frame_sampling}
\end{table}

Random-frame training achieves the best performance on all metrics. These results support molecular-dynamics frame sampling as a principled form of structural data augmentation. 
Moreover, EDTSurf lags behind AlphaSurf and benefits less from dynamic augmentation. This could stem from EDTSurf oversmoothing small surface pockets.

\section{Discussion}

Going back to the foundations of molecular surface computations, we notice that existing surface-based learning methods could use coarser and faster surfaces. AlphaSurf builds a mesh directly from the $\alpha$-complex in 27 ms with about 1.3k vertices, without any parameter tuning. This is about 10× faster than coarsened MSMS at matched size, and 2–3× faster end-to-end, where spectral computations dominate. At this cost, it remains competitive with MSMS-based meshes on MaSIF-Ligand and Pinder-Pair, whereas low-resolution EDTSurf of similar cost loses accuracy. This makes on-the-fly surface computation practical: noise augmentation improves Pinder-Pair AUROC by 0.2–0.8 points, training on MD frames improves MISATO F1 by 2.2 points, and the surface generation of S3F becomes about 80 times cheaper with unchanged ProteinGym performance.

Our work also has several limitations. Most of the preprocessing time lies in spectral computations. In the future, using smaller models and fewer eigenvectors would result in an even lighter approach, cutting the runtime by another order of magnitude. Investigating the performance of such an approach represents an interesting follow-up. Finally, since AlphaSurf meshes can be recomputed whenever atoms move, surface encoders could be integrated into generative models, either to score candidate binders or as a message-passing component of the model, toward surface-aware protein generation.

\ificlrfinal

\subsubsection*{Acknowledgments}
V.M. is supported by a Junior Springboard Prairie program, funded by the ANR project ANR-23-IACL-0008. This work was performed using HPC resources from GENCI–IDRIS (Grant AD010315435R1). F.C. is partially supported by the 3IA Côte d'Azur 2030 (grant ANR-23-IACL-0001).

\fi
\subsection*{Reproducibility Statement}
To facilitate reproducibility, the implementation of AlphaSurf and the code for all experiments are provided in the public repository linked in the abstract. Full algorithmic details and theoretical proofs, including the tufting procedure (Algorithm~\ref{alg:tufting}) and the proof of Theorem~\ref{thm:isotopy}, are given in Appendices~\ref{sup:sec:math}, \ref{sup:sec:isotopy}, and \ref{sup:sec:Tufting}. Dataset preprocessing steps, data splits, baseline configurations, hyperparameters, and evaluation protocols are documented in Appendices~\ref{sup:sec:pinder_filtering}, \ref{sup:sec:hyperparams}, and \ref{app:heat}, with hardware details and runtime breakdowns reported in Appendix~\ref{sup:sec:preprocessing_timings}. All experiments rely on publicly available benchmarks, with supervised results reported across three random seeds.


\bibliography{references}
\bibliographystyle{iclr2027_conference}

\newpage

\appendix

\begin{center}
    {\huge \textbf{Appendix}}
\end{center}

\setcounter{table}{0}
\renewcommand{\thetable}{S\arabic{table}}

\setcounter{figure}{0}
\renewcommand{\thefigure}{S\arabic{figure}}

\section{Further Mathematical Explanations on Surface Computations}
\label{sup:sec:math}

\paragraph{Relation between $\Kalpha{0}$ and the Boundary of a Union of Balls.}

The theory of weighted $\alpha$-complexes is non-trivial, see \cite[Table 5.1]{edelsbrunner1992weighted} and \citep{edelsbrunner1996triangulation}. 
Assume we want to compute the boundary $\buballs$ of a collection of balls $\{ B_i\}$. As mentioned in the main text, we use $\calS = \{ B_i(x_i, r_i+r_w)\}$ to define the SAS.
In the following, we just provide the link between the so-called {\em singular} and {\em regular} simplices of $\Kalpha{0}$ for these balls, and $\buballs$.

\medskip

In short, singular and regular simplices make the following contributions to $\buballs$:

A {\em singular} simplex in $\Kalpha{0}$ is a simplex which does not have any coface. That is, this simplex is not the face of a higher dimensional simplex. 
Cases of interest contributing to $\buballs$ are:
\begin{itemize}
\item singular vertex: contributes a full sphere. (Does not happen in proteins since all protein atoms have covalent bonds.)
\item singular edge: contributes the full circle defined by two intersecting spheres. (Typically happens to atoms at the {\em tip} of side-chains.)
\item singular triangle: contributes the two intersection points defined by its three spheres. (Happens in {\em thin} regions of the protein, when atoms form a layer.)
\end{itemize}

A {\em regular} simplex in $\Kalpha{0}$ is a simplex which is not singular and satisfies either condition: it belongs to the convex hull (the boundary of the Delaunay/regular triangulation), or it belongs to the interior and does not have all its cofaces in $\Kalpha{0}$.
Cases of interest contributing to $\buballs$ are:
\begin{itemize}
\item regular vertex: contributes one or several spherical caps.
\item regular edge: contributes one or several circle arcs.
\item regular triangle: contributes one of the two intersection points defined by its three spheres.
\end{itemize}

\paragraph{Computing the $\alpha$-Complex.}
It should also be noted that the computation of the (regular) Delaunay triangulation can be unstable, as rounding errors in (nearly) degenerate configurations confuse the logic of the algorithms \citep{kettner2008classroom}. For this reason, the effective calculations of $\alpha$-complexes only became possible with the engineering on number types and geometric predicates, as performed within the Computational Geometry Algorithms Library (CGAL) \citep{cgal}. In practice, we use the \href{https://doc.cgal.org/latest/Alpha_shapes_3/index.html}{Fixed\_alpha\_shape\_3} class from CGAL.

\paragraph{Reduced Surface.}
The reduced surface of MSMS \citep{sanner1996reduced} is obtained by rolling a water probe on the atoms: its vertices, edges, and triangles are the atoms in contact with the probe, alone, by pairs, and by triples.
More specifically, the reduced surface is a data structure with a dual nature:
on the one hand it contains the simplices of  $\Kalpha{0}$ contributing to the SAS/SES surface; on the other hand, it contains the geometric description of the surface cells encoded by these simplices. 

It should be stressed that the simplicial complex part of the reduced surface suffers from the same defects as $\partial|\Kalpha{0}|$ (Section~\ref{par:eps}). In particular, an atom contributing two disconnected spherical patches to the SAS is a single vertex of the reduced surface, which merges both patches. Our operations, including tufting (Section~\ref{sec:mesh_building}), fix these limitations and enable learning
from our simplicial complex.

\section{Isotopy}
\label{sup:sec:isotopy}

\subsection{Preliminaries}
\label{sup:sec:proof}

\subsubsection{Molecular Surfaces}

Consider a collection of atoms $A_i(x_i, R_i)$ and a water probe $r_w$.
The enlarged atoms are denoted $S_i(x_i, R_i+r_w)$, and the union of
the balls $\cup_i B_i$ associated to the spheres $S_i$ is denoted $U$.

Our focus is on the following molecular surfaces:
\begin{itemize}
\item The solvent accessible surface, that is the boundary of the union of balls:
\begin{equation*}
\sasurf{ \{ A_i \} }.
\end{equation*}
For the sake of conciseness, we simply write $\sasurf$ in the sequel.

\item The solvent-excluded surface (aka Connolly) obtained from  $\sasurf$
using a probe of radius $r$:
\begin{equation*}
\SESurf[r]{ \sasurf { \{ A_i \}} }.
\end{equation*}
For the sake of conciseness, we simply write $\sesurf$ in the sequel.
\end{itemize}

We take for granted the construction of the Solvent Accessible Surface
$\sasurf$ and the Solvent-Excluded Surface $\SESurf$ using the
$\alpha$-complex~\cite{bdd-ccs-92,edelsbrunner1995union,edelsbrunner1996triangulation,mc-msr-96,cazals2011computing}.
In particular, we let $K$ stand for the set of singular and regular
simplices of the $0$-complex coding the boundary $\partial \cup_i S_i$.

\subsubsection{Polyhedral Offsets}
\label{sec:poly-offsets}

The $r$-offset $\Koffset$ of $K$ with a suitable value of $r$ --
determined in Section \ref{sec:apollonius}.
Let $B(\cdot, r)$ be a ball of radius $r$.  The $r$-offset is defined
using the Minkowski sum (pointwise addition) of the polygon or polyhedron with $B(\cdot, r)$
prior to taking the boundary:
\begin{equation}
\Koffset = \partial (K \oplus B(\cdot, r)).
\end{equation}

Since $K$ is a simplicial complex, its offset is a cell complex whose
structure is well known.

\begin{figure}[htb]
\centerline{\includegraphics[width=.5\linewidth]{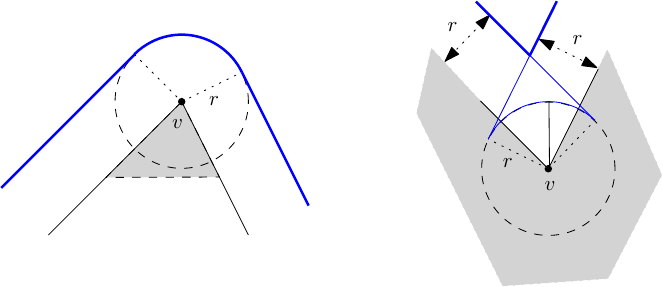}}
\caption{{\bf Offset of a polygon in 2D -- bold blue curve: convex versus reflex vertex.}
A convex (resp. reflex) vertex is characterized by an angle $<\pi$ (resp. $>\pi$).
For the latter, the offset does not contain a spherical arc.
} 
\label{fig:2D-offset-convex-reflex-vertex} 
\end{figure}

\paragraph{2D Case.} The offset involves segments and circle arcs, see \cite{wein2007exact}.
Of particular importance is the classification
of vertices as convex or reflex (Fig. \ref{fig:2D-offset-convex-reflex-vertex}),
since the latter do not contribute a circle arc to the offset.

\paragraph{3D Case.}
The offset involves planar facets, cylindrical parts, 
and spherical caps, see \cite{farouki1985exact,fogel2007exact}.
Generalizing the 2D case, of particular interest are the following:
\begin{itemize}
\item convex edges (angle between the incident triangles is $<\pi$):
 the outward-translated faces are joined by a cylindrical patch of radius $r$.

\item reflex edges   (angle between the incident triangles is $>\pi$):
the outward-translated face planes intersect along
a line parallel to the original edge. The edge-centered cylindrical patch is buried inside the offset.

\item vertices with no spherical cap. 
The radius-$r$ spherical offset of this vertex is covered by the
offset of incident edges and facets. 

\end{itemize}

In what follows, we assume that the combinatorial structure of the
offset $\Koffset$ has been determined, with reflex edges and vertices,
if any, appropriately handled.

\subsubsection{Cell Decompositions}

Given a curve (2D) or surface (3D), we use decompositions into a
disjoint union of open cells denoted $\cellcomplexX{\cdot}$.
 For example, for $\Koffset$:
\begin{equation}
\Koffset = \coprod_{e\in \cellcomplexX{\Koffset}} e.
\end{equation}
The topological closure of a cell is denoted $\closure{e}$.


\subsubsection{Proof Outline}

We establish an isotopy between the offset $\Koffset$ and the $\sasurf$ in two steps:
\begin{itemize}
\item Step 1:  build an isotopy between the offset $\Koffset$ and 
$\sesurf$ as follows:
\begin{enumerate}
\item (Simplicial complex coding the boundary of the union of balls)
 Compute the simplicial complex $K$ involving
the singular and regular faces of 0-complex of the balls $\{ S_i(x_i, R_i+r_w) \}$.

\item (Offset) Compute a valid offset radius $r$ for $\{ S_i \}$
and build the offset $\Koffset$. See Sec. \ref{sec:apollonius}.

\item (Decompositions) Build decompositions $\cellcomplexX{\Koffset}$ of
$\Koffset$, $\cellcomplexX{\sesurf}$ for $\sesurf$, whose fully
dimensional cells are in 1-1 correspondence.
See  Algorithm \ref{alg:build-decomposition-generic}.

\item (Explicit isotopy) Use the prismatic cells defined by the decompositions
to define the isotopy.
\end{enumerate}

\item Step 2: build an isotopy between  $\sesurf$ and $\sasurf$.
\end{itemize}

\subsection{Tangent Spheres, Apollonius Diagrams, and Offset Radii}
\label{sec:apollonius}

Our constructions involve probe spheres tangent to a set of
spheres corresponding to atoms. We note in passing that we use a radius $r$ determined as
explained below rather than the radius $r_w$ of the water probe
defining $\sasurf$ and the classical Connolly surface $\sesurf[r_w]$.

We therefore review basic properties of Apollonius diagrams coding tangencies between spheres.
\medskip

\paragraph{Apollonius Diagrams.}
The Apollonius diagram of a set of spheres $\{ A_i(x_i, R_i) \}$ is
defined using the so-called {\em additively weighted}
distance~\cite{boissonnat2006curved}:
\begin{equation}
\forall x\in \Rd: f(x) = \min_i ( \vvnorm{x-x_i} - R_i ).
\end{equation}

\begin{figure}[htb]
\centerline{\includegraphics[width=.4\linewidth]{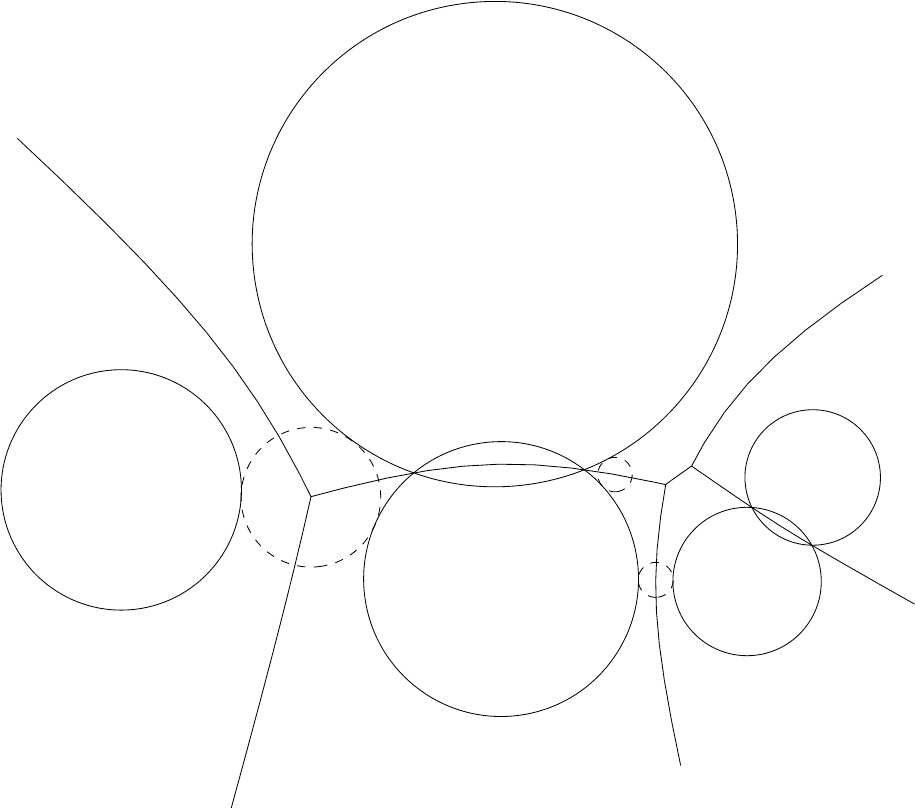 }}
\caption{{\bf The Apollonius diagram of five circles in 2D, with bi/tri tangent circles dashed.}
The bisectors are branches of hyperbola.} 
\label{fig:apollonius} 
\end{figure}

The Apollonius diagram is the Voronoi diagram obtained with this
distance.
For spheres of different radii in 3D (resp. 2D), the bisector is a
single sheet of a two-sheeted hyperboloid of revolution (resp. a
branch of hyperbola) -- \cite{boissonnat2006curved} and
Fig. \ref{fig:apollonius}.
This is in stark contrast with power diagrams whose bisectors are flats.
\medskip

Computationally, the Apollonius diagram of $n$ spheres in $\Rd$ is in
correspondence with the power diagram of spheres in $\Rd{d+1}$.  Its
complexity is $O(n^{\lfloor d/2 \rfloor +1})$ and it can be computed
in time $O(n^{\lfloor d/2 \rfloor +1})\log
n$~\cite{boissonnat2006curved}.

\paragraph{Weak Feature Size.}
The classical Morse-Smale theory for smooth functions 
\cite{milnor1963morse} generalizes to
the setting of {\em distances} 
used to build Voronoi diagrams~\cite{chazal2009sampling,buchin2005flow,cazals2008robust}.

For a point $x$ outside the union of balls $U$, let the {\em active set}
be the set of balls at equal distance from $x$:
\begin{equation}
I(x) = \{ i \mid    \vvnorm{x-x_i} - R_i = f(x) \}.
\end{equation}
A point $x$ is termed {\em critical} provided that the following holds
\begin{equation}
x \text{ critical } \Leftrightarrow x\in \text{ConvexHull}\{ x_i, i\in I(x) \}.  
\end{equation}
Following \cite{chazal2009sampling}, we define the {\em weak feature size} (wfs)
\begin{equation}
\wfs{U} = \inf{ f(x): x\not\in U, x \text{ critical } }.  
\end{equation}
Recall that the notion of wfs is more stringent than that of reach:
the reach is defined by a number of {\em nearest neighbors} $\geq 2$.
At a reach point, one can in general {\em move away} from the shape to increase the distance.
At a critical point, this possibility does not hold: the point is precisely critical because
the gradient is not defined and the direction to move away is ambiguous.
\medskip

In the constructions below, we use a quantity $r$ smaller than
the $\wfs$ of the balls $S_i$.
Enumerating its Voronoi vertices suffices to determine the $\wfs$.


\subsection{Building the Decompositions of \texorpdfstring{$\Koffset$}{the offset} and \texorpdfstring{$\sesurf$}{SES}: The Generic Case}

The construction of the decomposition $\cellcomplexX{\Koffset}$ and
$\cellcomplexX{\sesurf}$ 
combines two geometric constructions via two operations,
and can be summarized generically by Algorithm \ref{alg:build-decomposition-generic} :
\begin{itemize}
\item Build the offset $\Koffset$;
\item Computation of the boundary of a union of balls using the $\alpha$-complex \cite{edelsbrunner1996triangulation},
and proceed with $\sasurf$ and $\sesurf$;
\item Perform forward and backward projections 
(of $(d-1)$-cells) between  $\Koffset$ and $\sesurf$.
\end{itemize}

\begin{algorithm}
\begin{algorithmic}
\Procedure{\buildDecompositionsTwo}{$\Koffset, \sesurf$}
\State Compute $\Koffset$, processing reflex vertices/edges
\State Compute $\sesurf$
\State Perform the backward projection: project the $(d-1)$-cells of $\sesurf$ onto $\Koffset$
\State Perform the forward projection: project the $(d-1)$-cells of $\Koffset$ onto $\sesurf$ 
\State Infer the decompositions $\cellcomplexX{\Koffset}$ and $\cellcomplexX{\sesurf}$.
\EndProcedure
\end{algorithmic}
\caption{{\bf Generic algorithm building the decompositions $\cellcomplexX{\Koffset}$ and $\cellcomplexX{\sesurf}$.}}
\label{alg:build-decomposition-generic}
\end{algorithm}

\clearpage
\subsection{The 2D Case}

\begin{figure}[htb]
\centerline{\includegraphics[width=\textwidth]{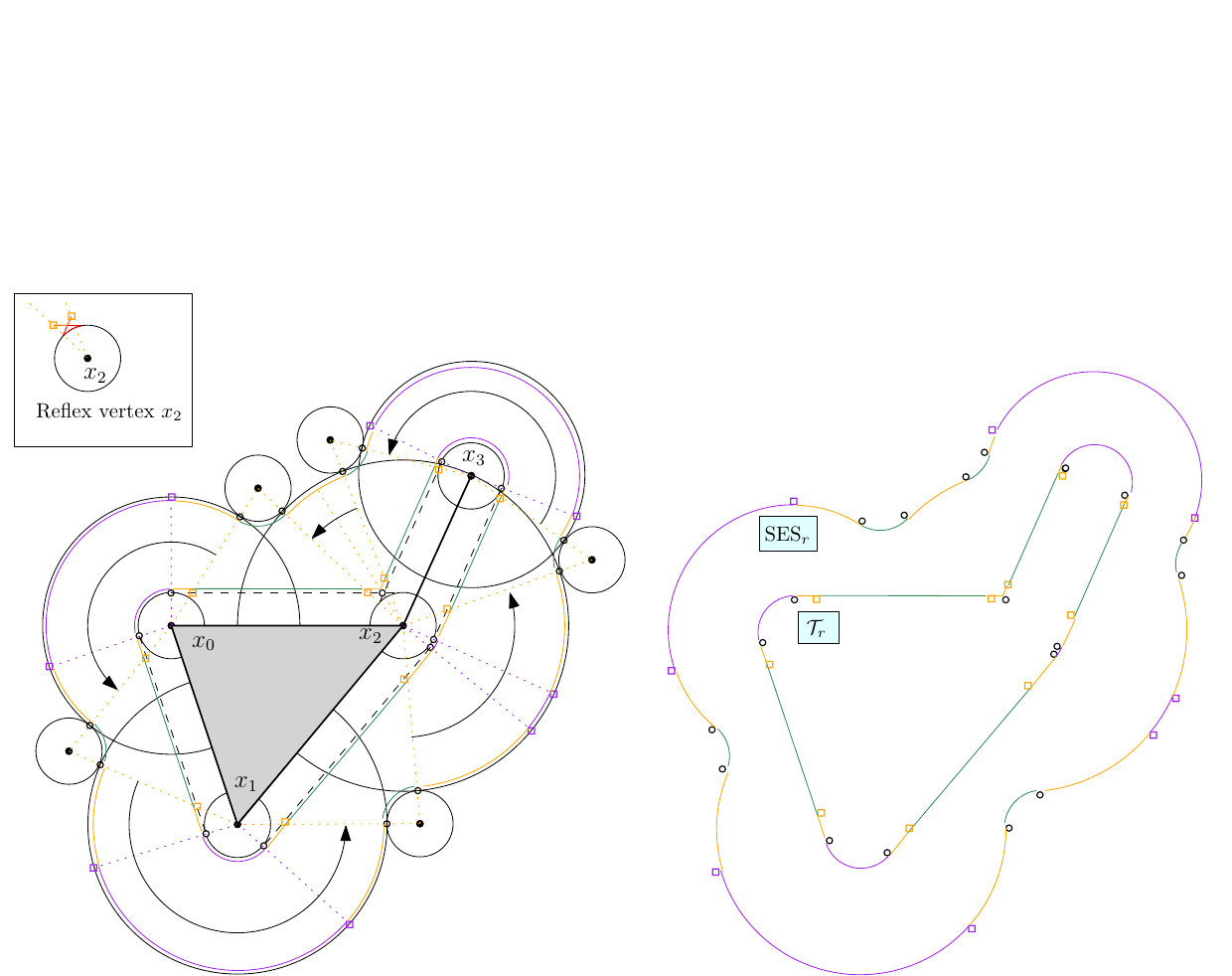}}
\caption{ {\bf Constructing the mapping between     $\cellcomplexX{\Koffset}$ for the offset and     $\cellcomplexX{\sesurf}$ for the SES: example.}  In this example,
  the complex $K$ coding $\sasurf[r_w]$ consists of the three edges bounding the triangle --
  which are regular edges in the $\alpha$-complex, and the singular
  edge $(x_2,x_3)$. Note that the angle $\angle x_0x_2x_3$ is concave:
the vertex $x_2$ in the context of edges $x_0x_2$ and $x_2x_3$ is reflex,
 so that the offset $\Koffset$ does not have a spherical cap.
The cell of the offset mapped to the circle arc is the orange kinked line-segment.
The 1-to-1 correspondence between cells of $\Koffset$ and cells
of $\sesurf$ is suggested by the color code.  }
\label{fig:partitions2D-example}
\end{figure}

In 2D, remembering that one rotates around vertices and
collects consecutive cofaces (triangles), as each such coface defines
one intersection point between two circles bounding the union of
balls.
The corresponding 2D case --
 Algorithm \ref{alg:build-decomposition-2D}, mainly consists of
 calling a procedure $\circularSweep{S_i, (a,b)}$ to handle the circle
 arcs contributed by a given atom.
This procedure involves two key operations:
\begin{itemize}
\item Backward projection: 
perform a central projection from selected points from $\sesurf$ onto $\Koffset$;

\item Forward projection: ditto for selected points from $\Koffset$ onto $\sesurf$.
\end{itemize}
The former (resp. latter) projection refines cells from $\Koffset$ (resp. $\sesurf$),
so as to obtain a 1-to-1 correspondence between these two refinements
(Fig. \ref{fig:partitions2D}, Fig. \ref{fig:partitions2D-example}, Remark \ref{rmk:graphical-conventions}).
These refinements precisely define $\cellcomplexX{\Koffset}$ and
$\cellcomplexX{\sesurf}$, and the correspondence between cells follows immediately:
\begin{proposition}
\label{prop:projections2D}
There is a one-to-one correspondence between the 1-cells of $\cellcomplexX{\Koffset}$
and those of $\cellcomplexX{\sesurf}$, specified as follows:
\begin{itemize}
\item Segment from $\cellcomplexX{\Koffset}$  mapped to 
a circle arc from $\cellcomplexX{\sesurf}$
via a central projection from an atom center. 
(Convex vertex of $K$; color code on figures: orange.)

\item 
Circle arc from  $\cellcomplexX{\Koffset}$  mapped to 
a circle arc from $\cellcomplexX{\sesurf}$
via a central projection from an atom center.
(Convex vertex of $K$; color code on figures: purple.)

\item  Kinked line-segment from $\cellcomplexX{\Koffset}$  mapped to 
a circle arc from $\cellcomplexX{\sesurf}$
via a central projection from an atom center.
(Reflex vertex of $K$; color code on figures: orange.)

\item Re-entrant arc;  Segment 
$\cellcomplexX{\Koffset}$ 
mapped to a re-entrant arc from $\cellcomplexX{\sesurf}$
via a central projection from a probe center.
(Two vertices; color code on figures: green.)
\end{itemize}
\end{proposition}
\medskip

\begin{remark}
By convention, we map the offset $\Koffset$ onto $\sesurf$; we
therefore simply denote a projection as $\pi$, implicitly referring to
$\projpia$ or $\projpipi$ -- the latter for a central projection defined from a probe center.
\end{remark}
\medskip

\begin{remark}
\label{rmk:graphical-conventions}
Graphical convention for 2D illustrations.
\begin{itemize}
\item Points defining the natural cell decomposition of the offset
  $\Koffset$ and the solvent-excluded surface $\sesurf$ are
  represented with circles.

\item Points used to define a partition of the previous
  decompositions, obtained via projections and intersections, are
  represented with colored squares (orange and purple).

\item Cells of the final decomposition   $\cellcomplexX{\Koffset}$ and 
$\cellcomplexX{\sesurf}$ are represented with colors (green, orange, purple).
\end{itemize}
\end{remark}


\begin{algorithm}
\begin{algorithmic}
\Procedure{\buildDecompositionsTwo}{$\Koffset, \sesurf$}
\For{each atom $S_i$}
\LComment{Sweep procedure $\circularSweep{S_i, (a,b)}$ for each circle arc contributed by $A_i$ to $\sesurf$}
\For{each circle arc $c=(a,b)$ of  $S_i$ contributing to $\sesurf$}

\State Back project $a$ and $b$ onto $\Koffset$ \Comment{Yields orange squares on $\Koffset$}


\State Forward project the 0-cells of $\Koffset$ onto the arc $(a,b)$ \Comment{Yields purple squares on $\sesurf$}

\For{Every pair of consecutive points  $a_i,a_{i+1}$ on the circle arc $c$}
\State Form a prismatic cell $V_i$ with floor and ceiling on $\Koffset$ and $\sesurf$ respectively
\EndFor
\EndFor
\EndFor
\LComment{Re-entrant caps are defined by pairs of atoms $(A_i, A_j)$}
\For{pairs of atoms $(S_i,S_j)$ defining a re-entrant cap on $\sesurf$}
\State Form a prismatic cell $W_i$ using the points constructed to build the cells $V_i$
\EndFor
\EndProcedure
\end{algorithmic}
\caption{{\bf The algorithm building the decompositions $\cellcomplexX{\Koffset}$ and $\cellcomplexX{\sesurf}$: 2D}}
\label{alg:build-decomposition-2D}
\end{algorithm}

\subsubsection{Isotopy between \texorpdfstring{$\Koffset$}{the offset} and \texorpdfstring{$\sesurf$}{SES}}
Consider two compact embedded surfaces $S$ and $T$ in $\Rd$, each
decomposed into finitely many closed patches.  In our case, 
$S=\Koffset$ and $T=\sesurf$, and the decompositions are given by
$\cellcomplexX{\Koffset}$ and $\cellcomplexX{\sesurf}$.
Note that by patches, we refer to the topological closure of
cells of dimension $d-1$  in $\cellcomplexX{\Koffset}$ and
$\cellcomplexX{\sesurf}$.
\bigskip

Consider two pairs of patches $(P_i,P_j)$ on $S$ and $(Q_i, Q_j)$ on
$T$, and $\Cij = P_i\cap P_j$ on $S$ and likewise $\Dij=Q_i\cap Q_j$
on $T$. We have defined above central projections $\pi_i$ and $\pi_j$:
\begin{equation*}
\pi_i: P_i \rightarrow Q_i; \pi_j: P_j \rightarrow Q_j.
\end{equation*}
By construction, these projections are identical on the shared
boundary $\Cij$ since the boundary corresponds to tangency points
between the probe and the spheres $S_i$.

By the pasting lemma, the continuous maps $\pi_i$, which agree
pointwise on all overlaps, define a continuous map $\pi: S\rightarrow
T$ whose restriction to $P_i$ is precisely $\pi_i$, that is $\pi_{\mid  P_i}=\pi_i$.
\bigskip

We now use this global map to define an isotopy,
that is a continuous map
\begin{equation}
H: S\times [0,1]\rightarrow \Rd  
\end{equation}
such that for every $t$, the map 
$H_t: x\mapsto H(x,t)$ is an embedding, 
namely a homeomorphism from $S$ onto its image $H_t(S)$.
Using the global map $\pi$, define
\begin{equation}
\label{eq:isotopy-eq}
\forall x\in S: H(x,t) = (1-t)x + t\pi(x), \forall t\in [0,1].
\end{equation}
We note that the following holds
\begin{equation}
\label{eq:pii-pij}
\forall x\in \Cij: (1-t)x + t\pi_i(x) = (1-t)x+ t\pi_j(x), \forall t\in [0,1].
\end{equation}
\medskip

We conclude with the following
\begin{theorem}
\label{thm:isotopy-1}
The mapping of Eq. \eqref{eq:isotopy-eq} is an isotopy, that is the surfaces
$\Koffset$ and $\sesurf$ are isotopic.
\end{theorem}

\begin{proof-not-ams}{black}

The map $H(x,t)$ which uses the global continuous map $\pi$ is jointly continuous in $x$ and $t$.

For $x\neq y$ in $S$, the segments $[x, \pi(x)]$ and $[y,\pi(y)]$
defined from central projections associated with cells $V_i$ and $W_i$
are disjoint, and since $H_t(x)$ and $H_t(y)$ belong to these
respective segments, they are disjoint. Thus, $H_t$ is injective for
every $t\in [0,1]$.

Because $S$ is compact and $\Rd{d}$ is Hausdorff, each continuous injection $H_t$
is an embedding.

We have that $H_0=\text{Id}_S$; and also $H_1(S) = \pi(S) = \cup_i
\pi_i(P_i) = \cup_i Q_i = T$.

Therefore, $H$ is an isotopy from $S$ to $T$.
\end{proof-not-ams}

\subsubsection{Step 2: Isotopy between \texorpdfstring{$\sesurf$}{SES} and \texorpdfstring{$\sasurf$}{SAS}}
\begin{figure}[htb]
\centerline{\includegraphics[width=\textwidth]{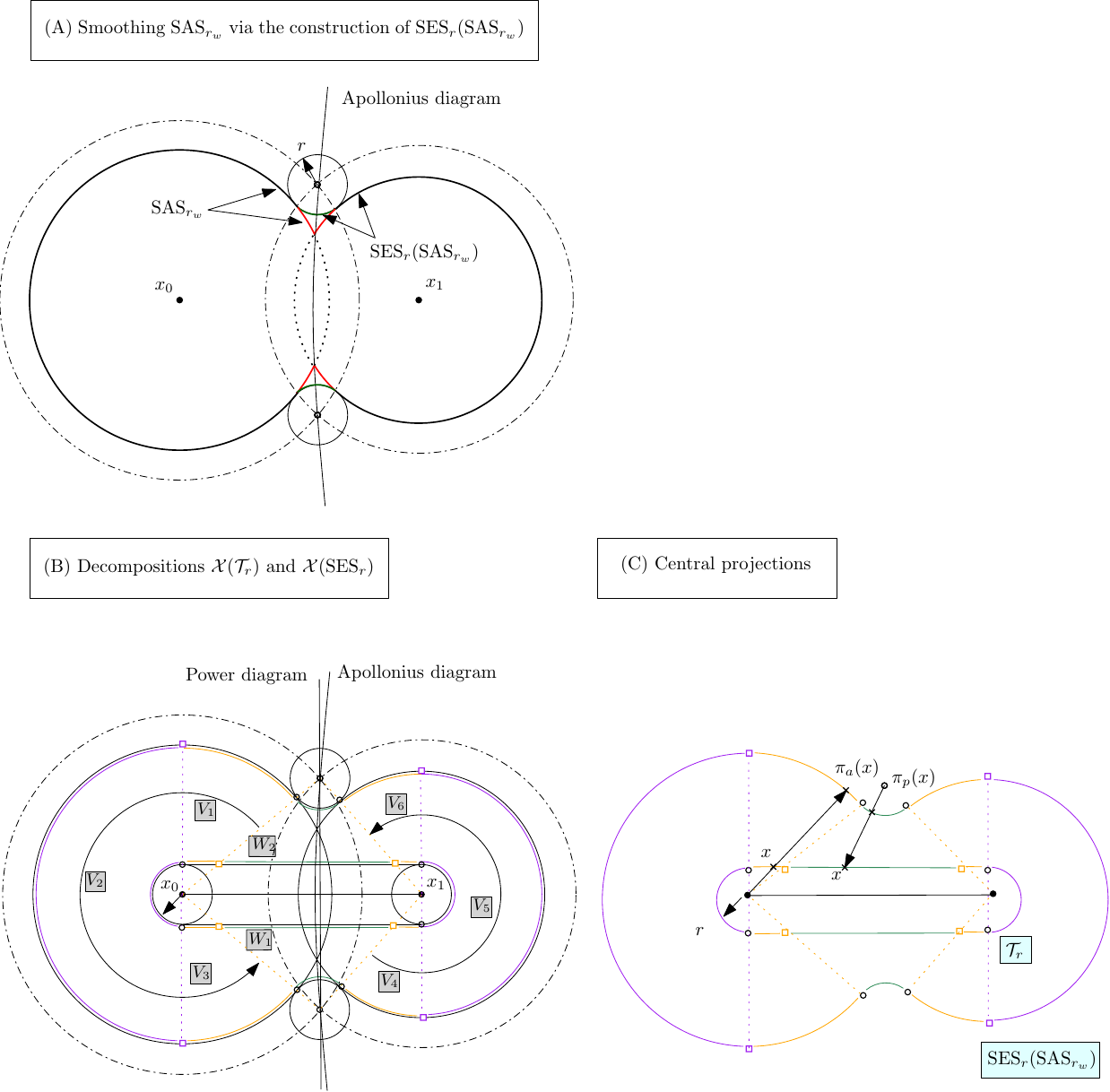}}
\caption{
{\bf Constructing the mapping between  $\cellcomplexX{\Koffset}$ for the offset and    $\cellcomplexX{\sesurf}$ for the SES in 2D: method illustrated
    with two balls centered at $x_0$ and $x_1$ whose convex hull defines a singular 1-simplex $(x_0,x_1)$.}
{\bf (A)} The solid balls represent the balls  $S_i(x_i, R_i+r_w)$ whose boundary defines
the solvent accessible surface $\sasurf$. The  probes of radius $r$
are used to smooth $\sasurf$, yielding $\sesurf[r]{\sasurf}$.
{\bf (B)} The probes are also used to define the offset $\Koffset$.
The circular sweeps $\circularSweep[i]{A_i}$ 
applied to each atom are indicated by the black circle arcs with a forward arrow.
These result in the creation of the prismatic cells $V_i$ and $W_i$.
{\bf (C)} The central projections $\projpia$ and $\projpip$, respectively 
defined from an atom center and a probe center.
}
\label{fig:partitions2D}
\end{figure}

To finalize the construction, we need to build an isotopy between
 $\sesurf$ and $\sasurf$. These surfaces
differ since the former has been smoothed by replacing two circle
arcs by a re-entrant arc (Fig. \ref{fig:partitions2D}(A)).
The two circle arcs excised meet at the intersection point between the
original spheres $S_i$.
The re-entrant arc can be split into two sub-arcs by computing the
intersection with the Apollonius bisector.

These points can be used to build an explicit isotopy between 
the re-entrant arc and the two circle arcs excised.

\clearpage

\subsection{The 3D Case}

\subsubsection{Sketch}

As sketched in Algorithm \ref{alg:build-decomposition-generic} and in
the proof of Theorem \ref{thm:isotopy-1}, the main difficulty is to
construct the partitions of $\cellcomplexX{\Koffset}$ and
$\cellcomplexX{\sesurf}$ from the associated backward and forward
projections (Fig. \ref{fig:players3D} for a 3D illustration of 
$\Koffset$ and $\sesurf$.)
\medskip

Recall the following:
\begin{itemize}
\item  The $r$-offset $\Koffset$ involves spherical caps, cylindrical caps,
and triangles~(Fig. \ref{fig:partitions3D}(C)).  (NB: the spherical
caps are denoted with a superscript $(r)$, namely
$\SphericalCap[(r)]$, to distinguish from those found on the
$\sesurf$.)
For a particular reflex edge (resp. vertex), the cylindrical (resp. spherical) components can be absent
-- Section \ref{sec:poly-offsets}.

\item The surface $\sesurf$ involves spherical caps contributed by the atoms, re-entrant caps contributed
by the probe spheres, and toroidal patches contributed by the probe sphere in contact with two atoms.
\end{itemize}
\medskip

We proceed in three steps:
\begin{enumerate}
\item Backward projection: project the $(d-1)$-cells of $\sesurf$ onto $\Koffset$,

\item Forward projection: project the $(d-1)$-cells of $\Koffset$ onto $\sesurf$.

\item Define decompositions $\cellcomplexX{\Koffset}$ and $\cellcomplexX{\sesurf}$ from these projections.
\end{enumerate}

\newcommand{\pictwidth}{0.25\textwidth}
\begin{figure}[htb]
\begin{center}
\begin{tabular}{cc}
\includegraphics[width=\pictwidth]{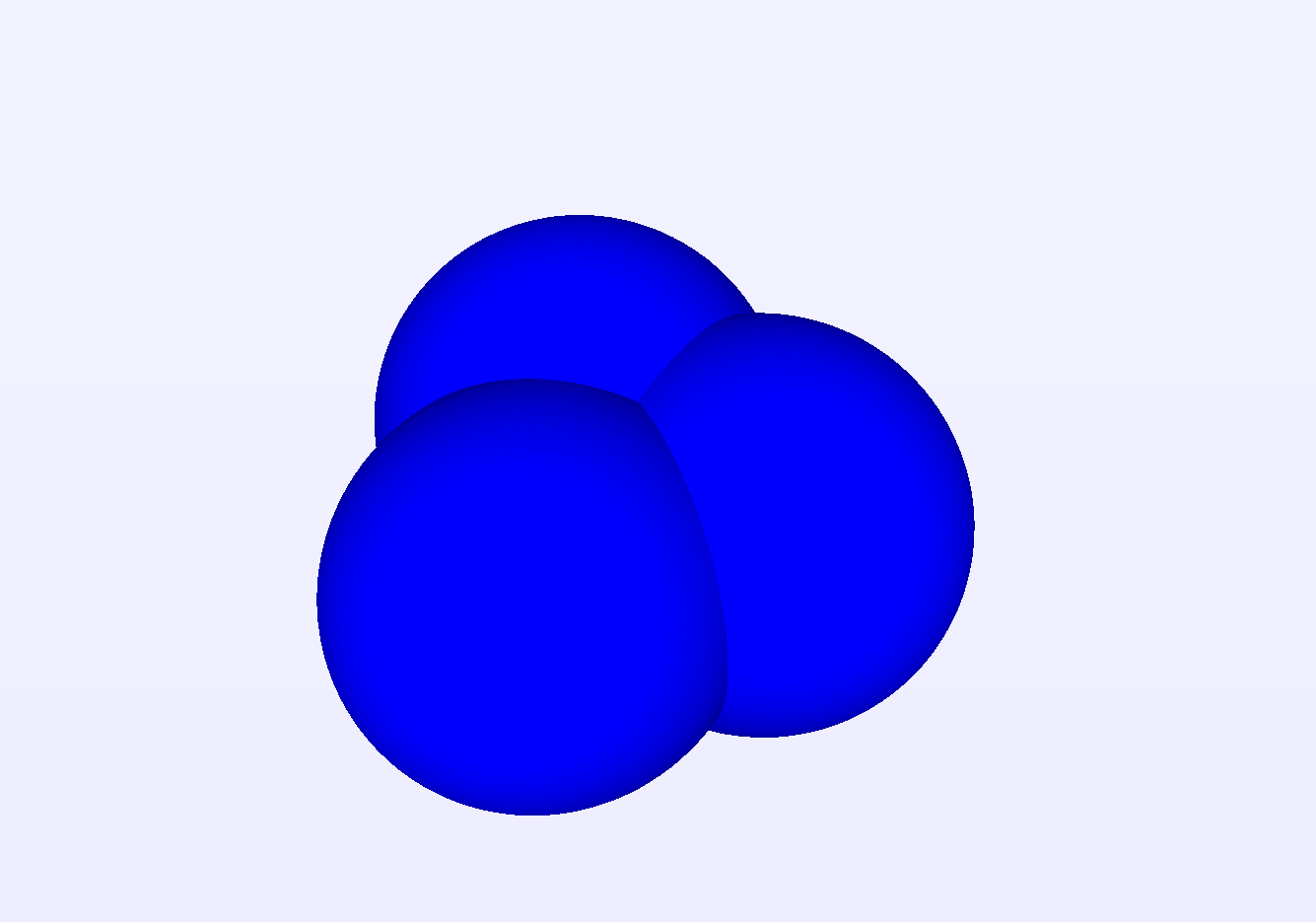} &
\includegraphics[width=\pictwidth]{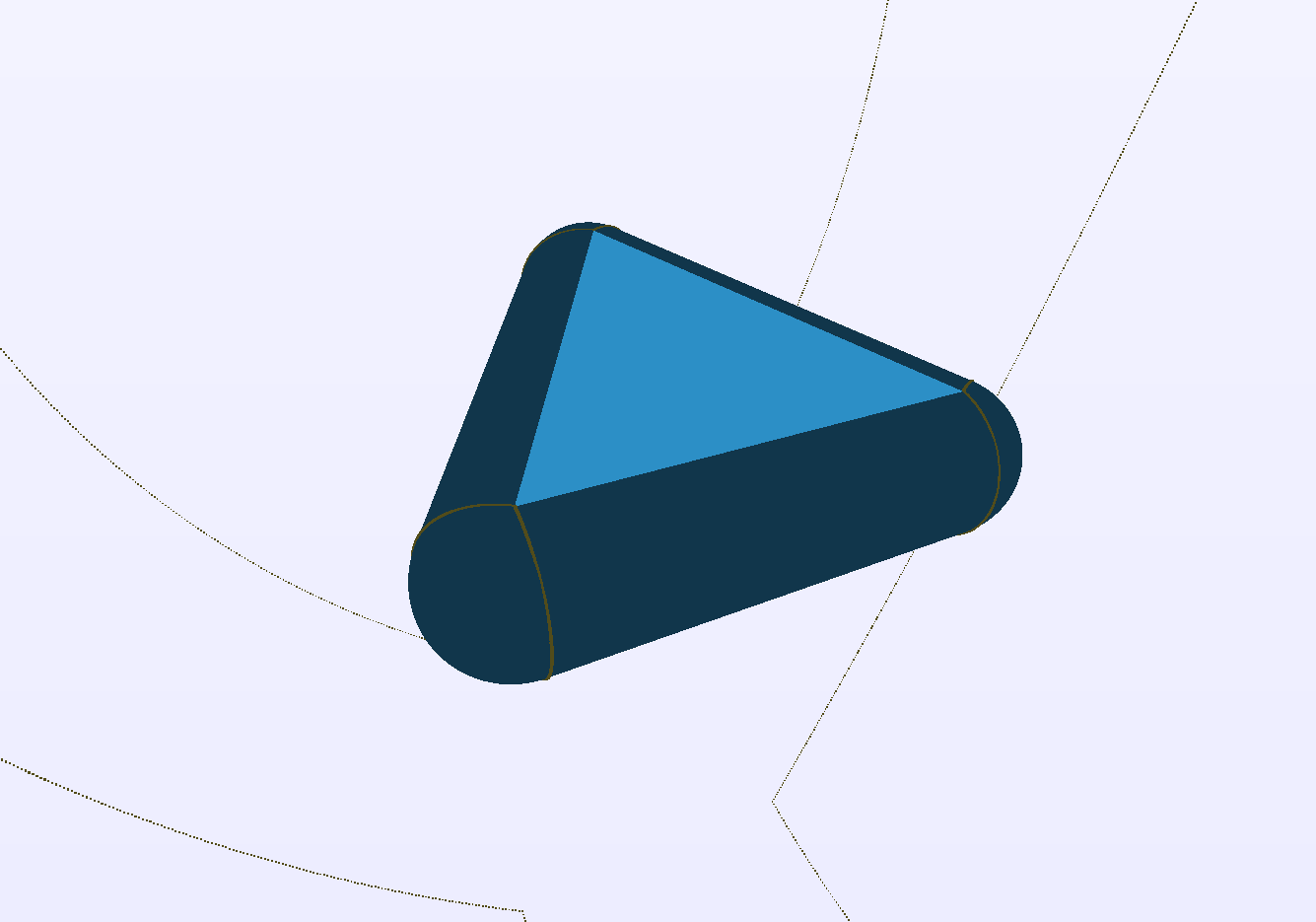} \\
VdW surface $\partial \cup_i A_i$ & Offset $\Koffset{\{ x_i,x_j,x_k\}}$.\\
\includegraphics[width=\pictwidth]{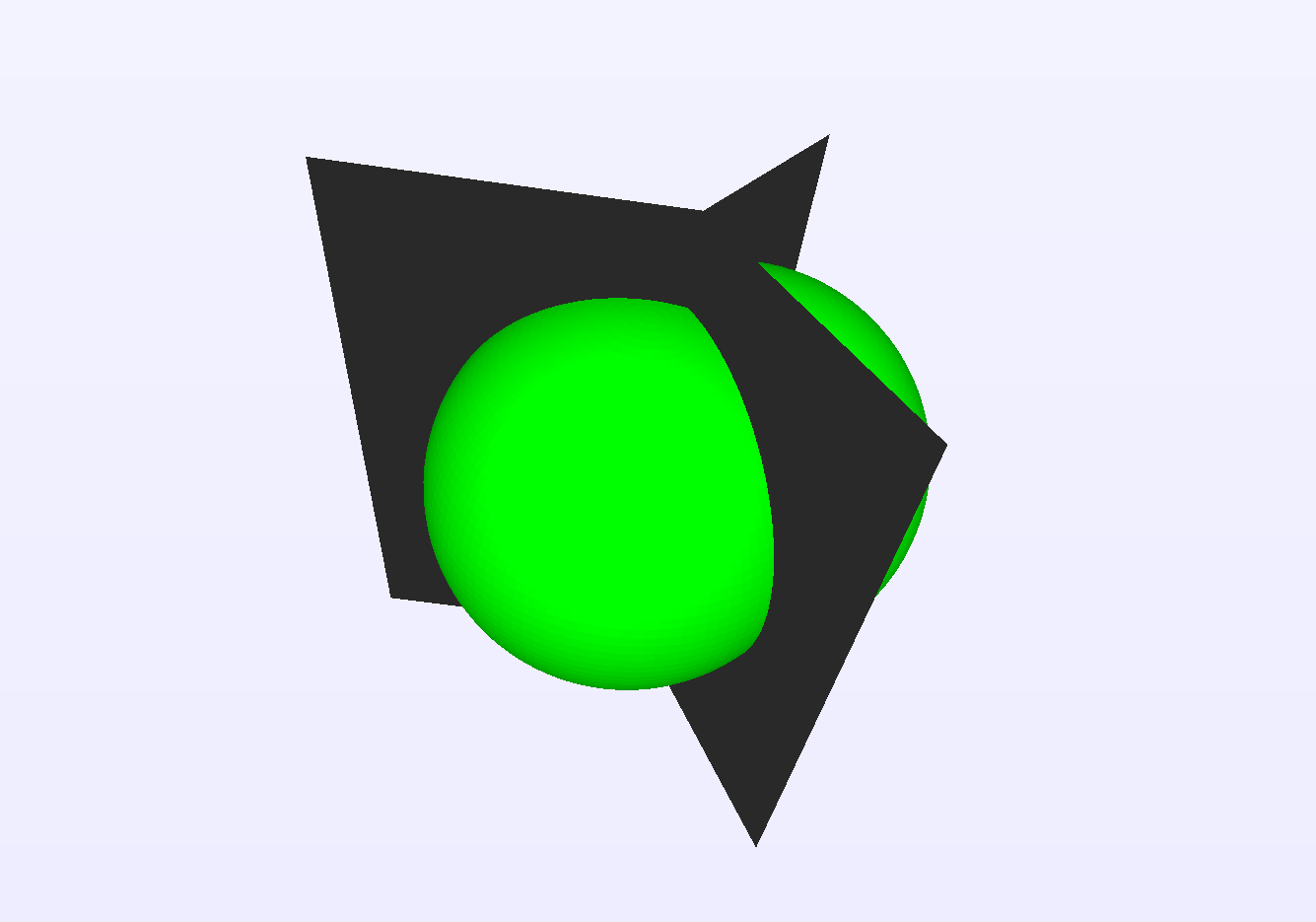} &
\includegraphics[width=\pictwidth]{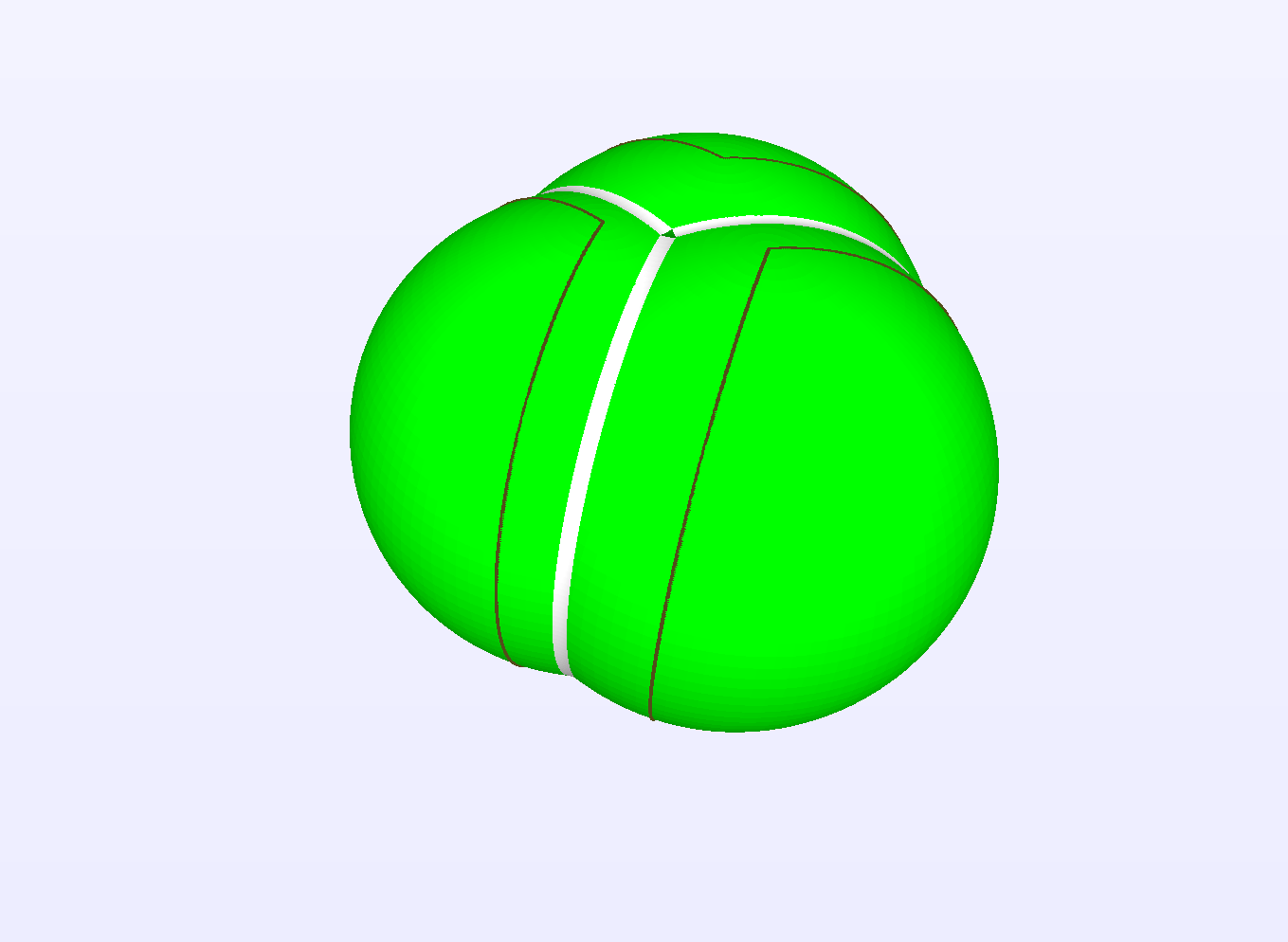}\\
$\sasurf$  and its radical flats & SES (Connolly) of the SAS \ie $\sesurf[r]{\sasurf}$\\
\end{tabular}
\end{center}
\caption{{\bf Partitioning the region between the offset $\Koffset$ and $\sesurf$: 
key constructions illustrated for the particular case of an acute singular triangle in 3D.}}
\label{fig:players3D}
\end{figure}

\clearpage
\subsubsection{Backward and Forward Projections}

\paragraph{Back Projecting $\sesurf[r]$ onto $\Koffset$.}
Let us use the following notations for the cells of the 
 solvent-excluded surface $\sesurf[r]$:
\begin{itemize}
\item $\SphericalCap{i}$: a spherical cap on $S_i$;
\item $\TorusStripe{ij}$: a toroidal patch  contributed by a probe in contact with two enlarged
atoms $S_i$ and $S_j$;
\item $\ReCap{ijk}$: re-entrant spherical caps  contributed by a probe in contact with three enlarged
atoms $S_i, S_j$, and $S_k$.
\end{itemize}
\medskip

The difficulty is to elucidate the structure of the cell complexes
$\cellcomplexX{\Koffset}$ and $\cellcomplexX{\sesurf}$, and the
correspondence between the cells.
\medskip

\begin{figure}[htb]
\begin{center}
\begin{tabular}{cc}
\includegraphics[height=.34\linewidth]{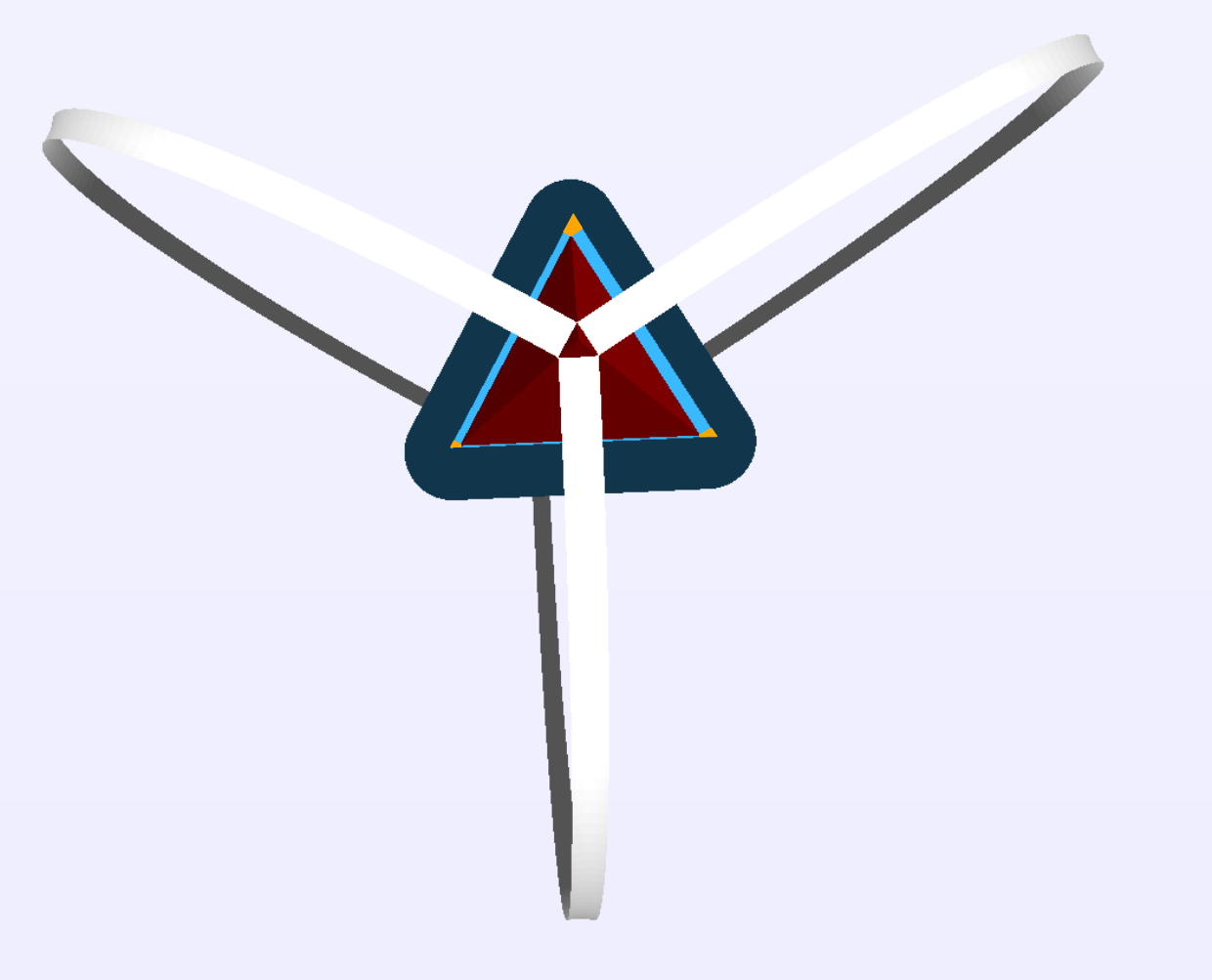}&
\includegraphics[height=.34\linewidth]{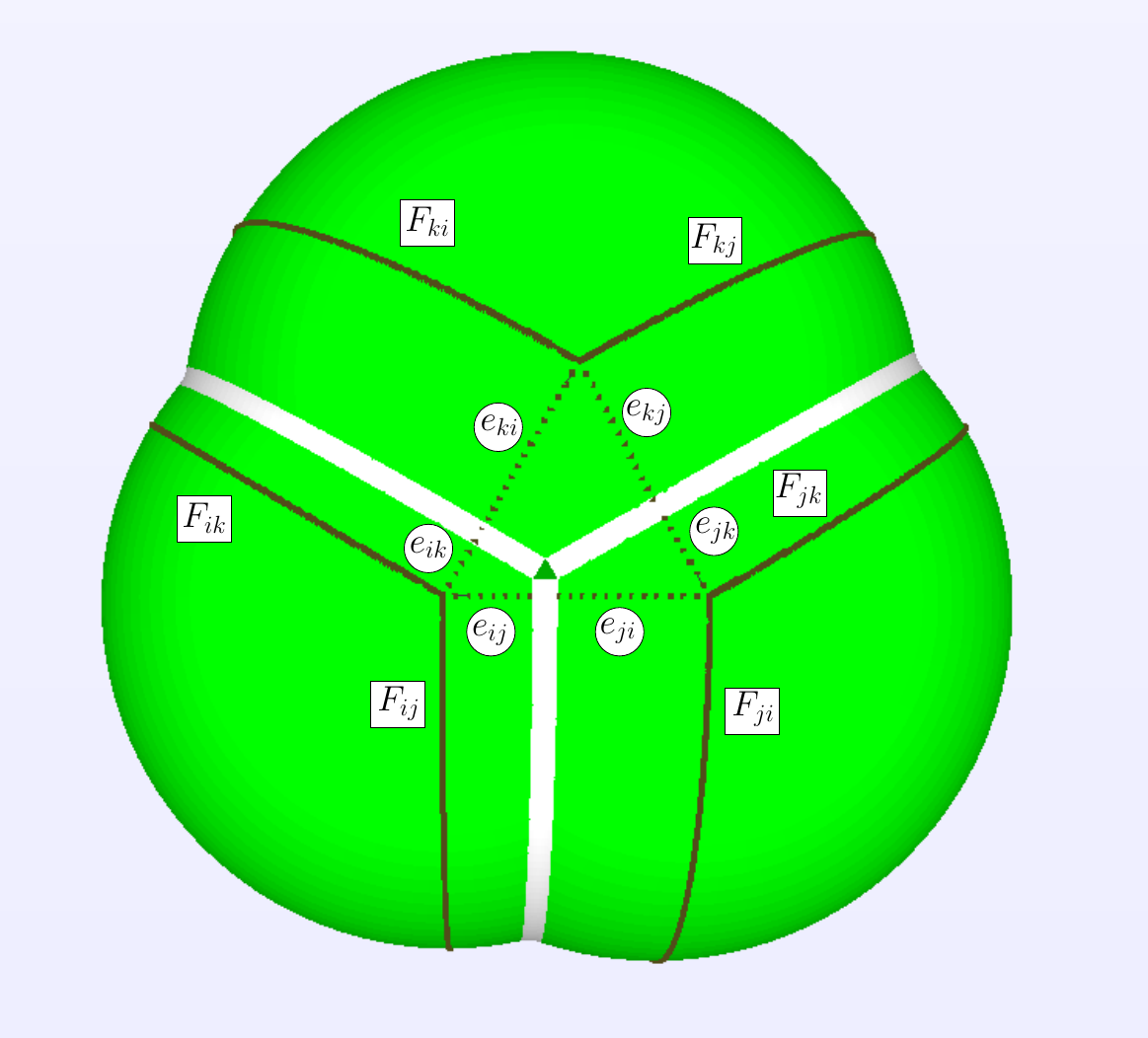}\\
(A)  Projection from $\sesurf$ to $\Koffset$ & (B) Projection from $\Koffset$ to $\sesurf$\\
\includegraphics[height=.34\linewidth]{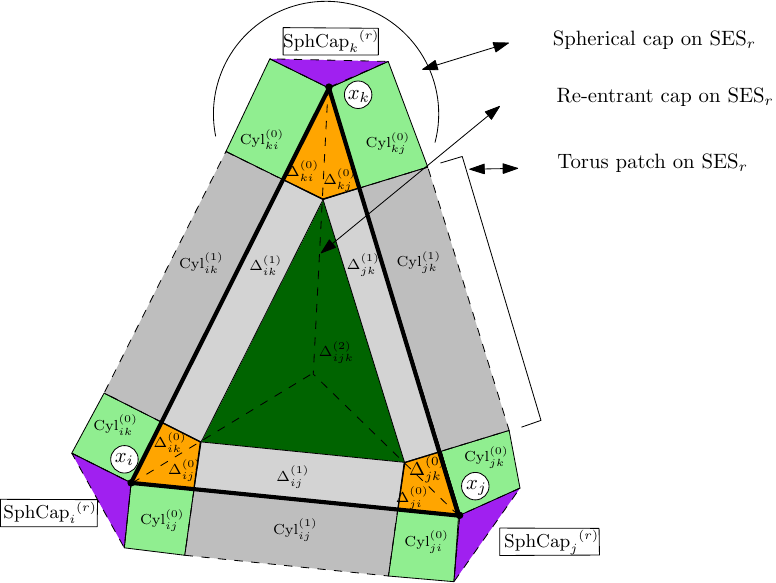} &
\includegraphics[height=.34\linewidth]{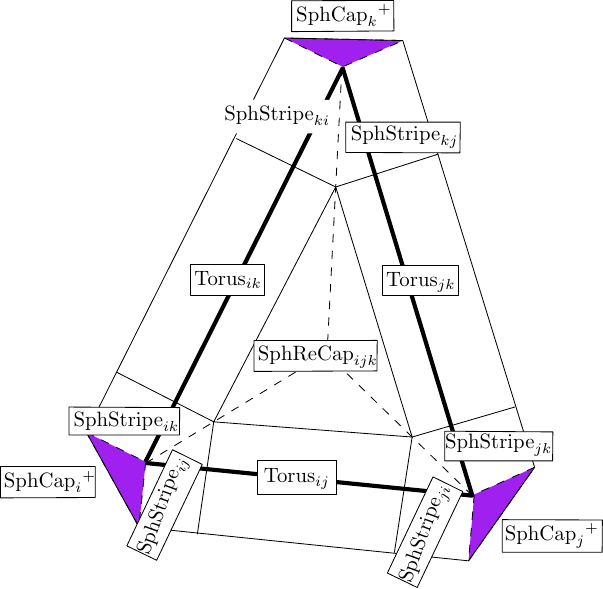}\\
(C) Induced offset decomposition & (D) Associated $\sesurf$ regions\\
\includegraphics[height=.34\linewidth]{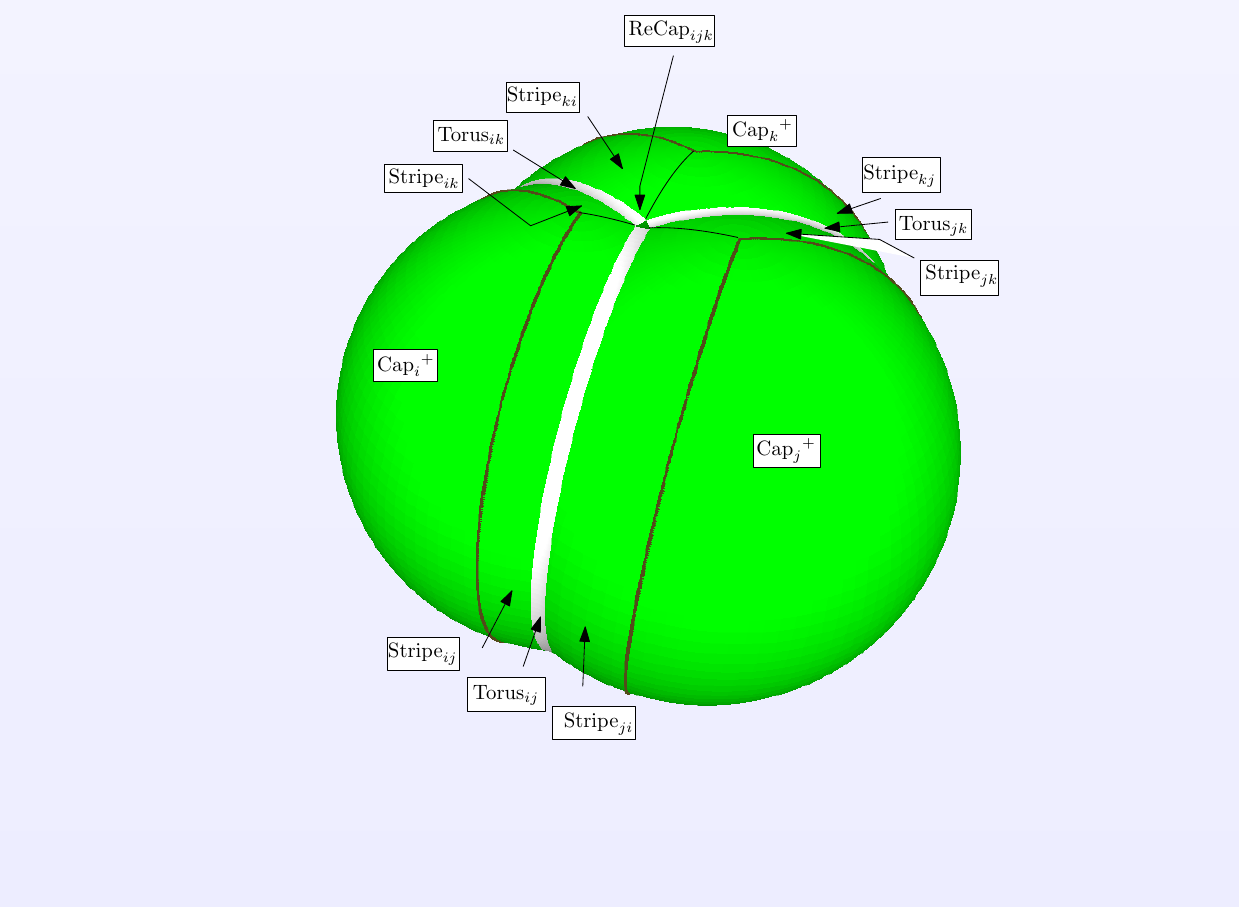}&
\includegraphics[height=.34\linewidth]{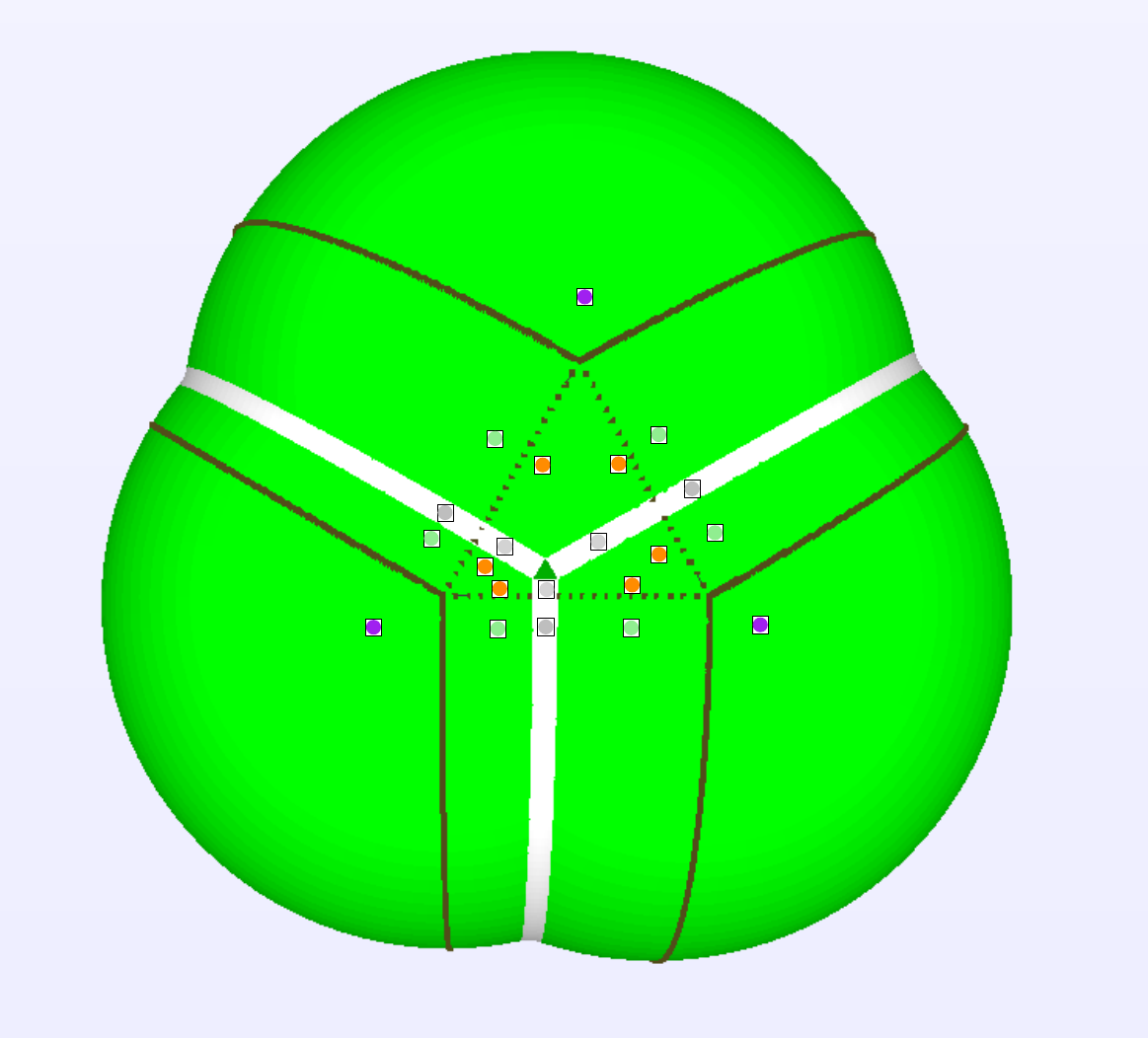}\\
(E) $\sesurf$ decomposition & (F) Mapping $\cellcomplexX{\Koffset}$ to  $\sesurf$
\end{tabular}
\end{center}
\caption{{\bf Mapping between  $\cellcomplexX{\Koffset}$ and $\cellcomplexX{\sesurf}$.}
{\bf (A)} Projection from $\sesurf$ to $\Koffset$:
top view of the central projection from the probe center $c$ through the atomic centers.
The triangles $(c,x_{i_1},x_{i_2})$ are displayed in red/burgundy.
{\bf (B)} Projection of $\Koffset$ to  $\sesurf$. 
The curves $F_{ij}$ are the central projections on the spheres $S_i$ of the 
circle arcs found on the offset $\Koffset$. (For a singular triangle, these two circle arcs define a digon.)
The curves $e_{ij}$ are the projections of the boundary of a triangle from $\Koffset$.
{\bf (C)} Decomposition $\cellcomplexX{\Koffset}$. See also Eq. \eqref{eq:cyl-decomp} and
Eq. \eqref{eq:triangle-core-decomp}.  
{\bf (D)} Regions of the $\sesurf$ surface associated with  $\cellcomplexX{\Koffset}$.
{\bf (E)} Regions of the $\sesurf$ .
{\bf (F)}  Mapping $\cellcomplexX{\Koffset}$ to  $\sesurf$.
The color tables reference the cells from (C).
}
\label{fig:partitions3D}
\end{figure}

The generic configuration on $\sesurf$ is that of a re-entrant patch connected to three toroidal patches
at the intersection of three spheres (Fig. \ref{fig:partitions3D}(A)).
When constructing $\sasurf$ underlying $\sesurf$, the generic pattern consists
of rotating around a regular edge shared by two regular triangles. 
(Note that the case of a singular triangle is covered by this case
since the rotation goes all the way to the opposite face of the same
triangle, while connecting the two intersection points shared by the
three spheres.)
\medskip

In practice, we project the 1-cells of $\sesurf$ onto the offset, namely
the circle arcs defining the re-entrant patch and those defining the toroidal patches.
Let  $\DeltaIJK=(x_ix_jx_k)$ be a regular (or singular) triangle.
To understand these projections, we build one pyramid centered at the
center $c$ of the probe sphere and with base the triangle $\DeltaIJK$
(Fig. \ref{fig:partitions3D}(A)):
\begin{itemize}
\item Re-entrant caps of $\sesurf$.
The plane through $cx_{i_1}x_{i_2}$
cuts the three spheres (the two atoms and the probe) into three great circles, so that
the configuration is that discussed in 2D.
This sets the correspondence between the re-entrant cap and the triangle core $\DeltaCore$.

\item To establish the correspondence between a toroidal patch $\TorusStripe{ik}$ and $\Koffset$,
consider the cross section of the three spheres (probe+two atoms) just discussed.
While sweeping  the patch $\TorusStripe{ik}$, one first
traces two  regions on $\Koffset$:  first, $\DeltaOne{ik}$ in the triangle, and then  $\CylZero{ij}$ on the cylinder.

\item At this point, the complement of the union between $\DeltaCore$
and the regions $\DeltaOne{ik}$ consists of three regions near the vertices of $\DeltaIJK$. Such regions
correspond to a single contact between the probe and the atomic spheres, and are thus spherical patches on the atoms.
We denote such regions $\DeltaZero{ij}$.
\end{itemize}

\paragraph{Forward Projecting $\Koffset$ onto $\sesurf[r]$.}
Next, we consider the projections of the 1-cells of $\Koffset$  onto $\sesurf[r]$,
including the projections of line segments shared by cylindrical and triangular cells,
and circle arcs shared by cylindrical and spherical cells.
These projections, which we denote  $e_{ij}$ and $F_{ij}$ respectively
on $\sesurf$, induce a decomposition of the three types of cells of $\sesurf$
(Fig. \ref{fig:partitions3D}(B)).

\clearpage
\paragraph{Cell Complexes  $\cellcomplexX{\Koffset}$ and  $\cellcomplexX{\sesurf}$.}
Using the previous projections, we define the following decomposition $\cellcomplexX{\Koffset}$ (Fig. \ref{fig:partitions3D}(C,D)). 
\begin{itemize}
\item Edge $(x_i,x_j)$: a cylindrical part $\CylIJ$.\\
The decomposition of this cylindrical part in $\cellcomplexX{\Koffset}$ reads as:
\begin{equation}
\label{eq:cyl-decomp}
\CylIJ = \CylCore \cup \CylZero{ij} \cup \CylZero{ji}
\end{equation}

\item Triangle $(x_i,x_j,x_k)$: a triangle $\DeltaIJK$.\\
The decomposition of this triangle in $\cellcomplexX{\Koffset}$ reads as
\begin{align}
\label{eq:triangle-core-decomp}
\DeltaIJK = \DeltaCore
& \cup \DeltaOne{ij} \cup \DeltaZero{ij} \cup \DeltaZero{ji}\\
& \cup \DeltaOne{jk} \cup \DeltaZero{jk} \cup \DeltaZero{kj} \notag\\
& \cup \DeltaOne{ik} \cup \DeltaZero{ik} \cup \DeltaZero{ki} \notag
\end{align}
\end{itemize}
\medskip

\noindent The decomposition $\cellcomplexX{\sesurf}$ 
follows immediately (Fig. \ref{fig:partitions3D}(B,E)), using:
\begin{enumerate}
\item Spherical caps $\SphericalCap$. Decomposed as
\begin{equation}
\label{eq:sph-cap-decomp}
\SphericalCap =  \SphericalCap[+] \cup_{v: \{ ii_1 i_2\} } \{ \SphericalStripe{i i_1}, \SphericalStripe{i i_2} \}
\end{equation}
\item Torus stripes $\TorusStripe$;
\item Re-entrant caps $\ReCap$
\end{enumerate}
Note the decomposition of a spherical cap by means of the union over all vertices
bounding the cap $v: \{ i i_1 i_2\}$. A vertex bounding a spherical cap is indeed defined by 
the intersection of three atoms whose indices are denoted $\{i, i_1, i_2\}$.
\bigskip

We summarize the previous constructions with the following
proposition which is the counterpart of the 2D case (Proposition \ref{prop:projections2D}):
\begin{proposition}
\label{prop:projections3D}
There is a one-to-one correspondence between the 2-cells of $\cellcomplexX{\Koffset}$
and those of $\cellcomplexX{\sesurf}$, specified as follows:
\begin{itemize}
\item Cells $\DeltaCore \in \cellcomplexX{\Koffset}$:
central projection $\projpipi$ from a probe center
with image on a re-entrant spherical cap of $\sesurf$.

\item Cells $\DeltaOne{ij}$ and $\CylCore$: 
central projection $\projpipi$ from a probe center
with image on a toroidal patch of $\sesurf$.\\
NB: one moves from  $\DeltaOne{ij}$ to  $\CylCore$
when the circle arc rotated to generate the toroidal patch
is in a plane perpendicular to that of the triangle.

\item Cells $\DeltaZero{ij}$ and $\CylZero{ij}$:
central projection $\projpia$ from an atom center
generating a spherical stripe $\SphericalStripe$ bounded by a circle arc
common with a toroidal patch and a circle arc
image of a 1-cell $F_{ij}$ on $\Koffset$.\\
NB: the transition from $\DeltaZero{ij}$ to $\CylZero{ij}$
obeys the same rule as the case above.

\item Cells $\SphericalCap[r]$: central projection $\projpia$
from an atom center onto a spherical cap of $\sesurf$.
\end{itemize}
\end{proposition}

Then,  Theorem \ref{thm:isotopy-1} readily applies using the mappings defined
by these central projections.

\section{Boundary Degeneracies}
\label{sup:sec:link-analysis}

Let $\mathcal{K}$ be a simplicial complex, and let $\sigma \in \mathcal{K}$ be a simplex.
\begin{enumerate}[label=(\roman*)]
    \item The \textbf{star} of $\sigma$ in $\mathcal{K}$, denoted $\mathrm{St}(\sigma, \mathcal{K})$, is the collection of all cofaces containing $\sigma$:
    \begin{equation}
        \mathrm{St}(\sigma, \mathcal{K}) \coloneqq \{\tau \in \mathcal{K} \mid \sigma \subseteq \tau\}.
    \end{equation}
    Its topological closure in $\mathcal{K}$ is the \textbf{closed star}, denoted $\overline{\mathrm{St}}(\sigma, \mathcal{K})$, defined as the smallest subcomplex containing all simplices of $\mathrm{St}(\sigma, \mathcal{K})$ and their faces.
    
    \item The \textbf{link} of $\sigma$ in $\mathcal{K}$, denoted $\mathrm{Lk}(\sigma, \mathcal{K})$, is the subcomplex consisting of all simplices in the closed star that are disjoint from $\sigma$:
    \begin{equation}
        \mathrm{Lk}(\sigma, \mathcal{K}) \coloneqq \{\tau \in \overline{\mathrm{St}}(\sigma, \mathcal{K}) \mid \tau \cap \sigma = \emptyset\}.
    \end{equation}
    Equivalently, $\tau \in \mathrm{Lk}(\sigma, \mathcal{K})$ if and only if $\tau \cap \sigma = \emptyset$ and the join $\sigma * \tau$ is a simplex in $\mathcal{K}$.
\end{enumerate}

For instance, for a 2-dimensional complex, for an edge $e = [u, v] \in \mathcal{M}$, the link $\mathrm{Lk}(e, \mathcal{M})$ is a 0-dimensional complex (a discrete set of vertices) comprising the opposite vertices $w$ for all triangles $[u, v, w] \in \mathcal{M}$ incident to $e$.

\subsection{Exhaustive Analysis of Boundary Degeneracies via Simplicial Links}

To establish why the list of topological defects in Section~\ref{par:eps} is exhaustive, we analyze the local neighborhood of the candidate boundary complex using the combinatorial tools of piecewise-linear (PL) topology~\citep{rourke1982introduction,edelsbrunner2001geometry}.

\paragraph{Link Criterion for 2-Manifolds.}
Let $\mathcal{M}$ be a 2-dimensional simplicial subcomplex of $\Kalpha{0}$ representing the naive geometric boundary. The complex $\mathcal{M}$ is a topological 2-manifold without boundary if and only if the open star of every simplex $\sigma \in \mathcal{M}$ is homeomorphic to an open 2-ball $\mathbb{R}^2$. Equivalently, the simplicial link $\mathrm{Lk}(\sigma, \mathcal{M})$ must satisfy:
\begin{equation}
\label{eq:manifold-link-condition}
\mathrm{Lk}(\sigma, \mathcal{M}) \cong S^{1 - \dim(\sigma)}.
\end{equation}
Because any simplex $\sigma \in \mathcal{M}$ has dimension 0, 1, or 2, systematically testing Condition~\eqref{eq:manifold-link-condition} across all three dimensions exhausts every possible local configuration:

\paragraph{Dimension 2 (Facets):}
For any 2-simplex $\tau \in \mathcal{M}$, the link is empty by definition: $\mathrm{Lk}(\tau, \mathcal{M}) = \emptyset \cong S^{-1}$. The relative interior $\mathrm{int}(\tau)$ is homeomorphic to an open disk $\mathbb{R}^2$. Consequently, the interior of a facet is always locally a manifold. The defect of a \emph{singular triangle} does not reside in its interior, but manifests in two ways:
\begin{enumerate}
    \item[(i)] Along its boundary edges, where the absence of adjacent tetrahedra leaves unshared 1-simplices with $|\mathrm{Lk}(e, \mathcal{M})| = 1 \ne 2$ (analyzed below).
    \item[(ii)] In the limit $r \to 0$, where $\Koffset$ consists of two distinct, parallel boundary sheets with opposing outward normals. Collapsing these two sheets onto a single geometric triangle requires facet duplication to preserve manifold orientation.
\end{enumerate}

\paragraph{Dimension 1 (Edges):}
For an edge $e \in \mathcal{M}$, Condition~\eqref{eq:manifold-link-condition} requires $\mathrm{Lk}(e, \mathcal{M}) \cong S^0$, which is the discrete 0-sphere consisting of exactly two points. Combinatorially, $|\mathrm{Lk}(e, \mathcal{M})|$ counts the number of incident boundary triangles. Any deviation violates the manifold criterion:
\begin{itemize}
    \item \textbf{A. Isolated / Dangling edges ($|\mathrm{Lk}(e, \mathcal{M})| = 0$):} The edge has no incident triangles. In $\Koffset$, the tubular boundary of radius $r$ around the 1-simplex shrinks into a 1-dimensional segment without 2D area.
    \item \textbf{B. Boundary edges ($|\mathrm{Lk}(e, \mathcal{M})| = 1$):} The edge belongs to exactly one boundary triangle, forming an open slit rather than a closed manifold.
    \item \textbf{C. Branching / Finned edges ($|\mathrm{Lk}(e, \mathcal{M})| \ge 3$):} Three or more surface sheets intersect along $e$, creating a non-manifold junction line.
\end{itemize}

\paragraph{Dimension 0 (Vertices):}
For a vertex $v \in \mathcal{M}$, the criterion demands $\mathrm{Lk}(v, \mathcal{M}) \cong S^1$. Combinatorially, $\mathrm{Lk}(v, \mathcal{M})$ is a 1-dimensional graph whose vertices represent neighbors of $v$ along edges in $\mathcal{M}$, and whose edges represent the incident boundary triangles. A finite graph is homeomorphic to $S^1$ if and only if it is non-empty, connected, and every vertex has degree 2 in the link:
\begin{itemize}
    \item \textbf{D. Isolated vertices ($\mathrm{Lk}(v, \mathcal{M}) = \emptyset$):} The spherical envelope of radius $r$ around an isolated atom contracts to a point.
    \item \textbf{E. Vertices incident to a problematic edge:} Any vertex in $\mathrm{Lk}(v, \mathcal{M})$ with degree $\ne 2$ corresponds directly to an incident edge with $|\mathrm{Lk}(e, \mathcal{M})| \ne 2$.
    \item \textbf{F. Pinch / Multi-patch vertices:} Every vertex in $\mathrm{Lk}(v, \mathcal{M})$ has degree 2, but the graph is disconnected into $m \ge 2$ cycles ($\bigsqcup_{k=1}^m S^1$). Geometrically, the neighborhood of $v$ is a cone over multiple circles. This can happen in two cases: i) multiple solvent-accessible patches of the same atom meet at a common vertex, or ii) an annular neck collapses as $r \to 0$ (splitting a connected component).
\end{itemize}

In short, we can map those cases to the singular and regular faces of our construction. Singular triangles result from case \textbf{B}. Singular and non-manifold edges result from cases \textbf{A} and \textbf{C}. Problematic vertices originate from case \textbf{F}. Case \textbf{D} does not happen in proteins and case \textbf{E} is handled by handling problematic edges.

\section{Tufting}
\label{sup:sec:Tufting}

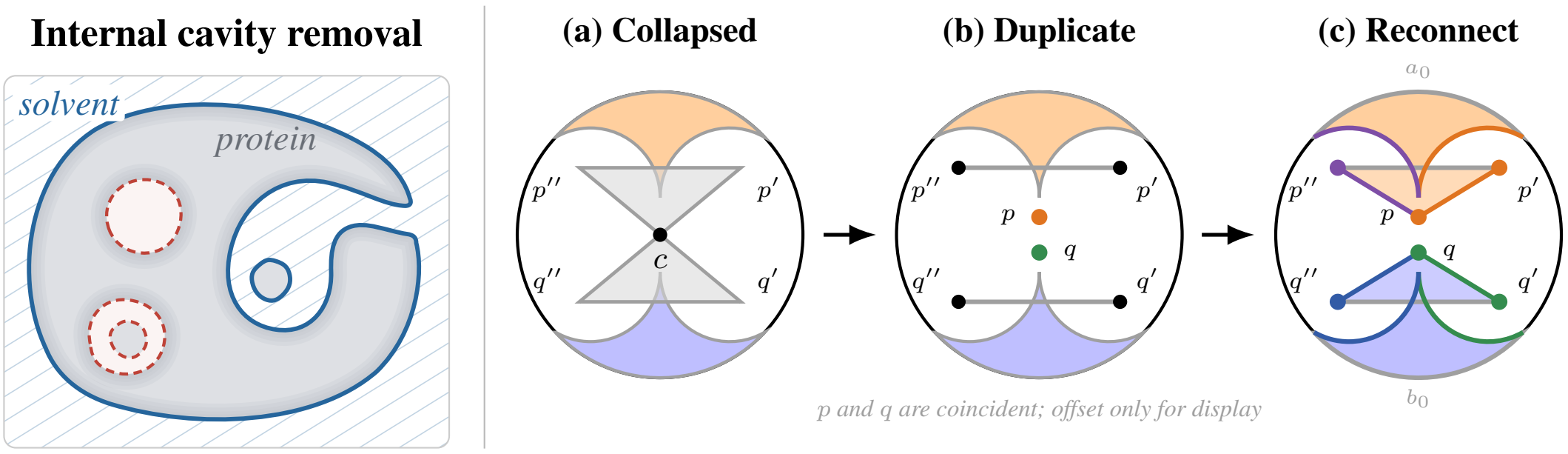
\begin{figure}[htbp]
\centering
\ifx\cavityfigrightbox\undefined\newsavebox\cavityfigrightbox\fi
\ifx\cavityfigleftbox\undefined\newsavebox\cavityfigleftbox\fi
\sbox\cavityfigrightbox{%
\resizebox{0.67\linewidth}{!}{%
\begin{tikzpicture}[
    baseline=(current bounding box.north),
    >=Latex,
    every node/.style={font=\small},
    ball/.style={draw=black,fill=white,line width=0.9pt},
    flow/.style={->,line width=1.1pt},
    edgegray/.style={draw=gray!75,line width=1.3pt},
    edgeone/.style={draw=edgeone,line width=1.35pt},
    edgethree/.style={draw=edgethree,line width=1.35pt},
    edgefive/.style={draw=edgefive,line width=1.35pt},
    edgesix/.style={draw=edgesix,line width=1.35pt},
    vertex/.style={circle,fill=black,inner sep=1.45pt},
    vertexone/.style={circle,fill=edgeone,inner sep=1.65pt},
    vertexthree/.style={circle,fill=edgethree,inner sep=1.65pt},
    vertexfive/.style={circle,fill=edgefive,inner sep=1.65pt},
    vertexsix/.style={circle,fill=edgesix,inner sep=1.65pt}
]
\definecolor{edgeone}{RGB}{224,116,32}
\definecolor{edgethree}{RGB}{126,78,166}
\definecolor{edgefive}{RGB}{52,140,78}
\definecolor{edgesix}{RGB}{50,91,166}

\def\toppatch{%
  \path[draw=gray!75,fill=orange!38,line width=0.9pt]
    (137:1.45) arc[start angle=137,end angle=43,radius=1.45]
    arc[start angle=60,end angle=180,radius=0.7067]
    arc[start angle=0,end angle=120,radius=0.7067] -- cycle;
}
\def\bottompatch{%
  \path[draw=gray!75,fill=blue!25,line width=0.9pt]
    (223:1.45) arc[start angle=223,end angle=317,radius=1.45]
    arc[start angle=-60,end angle=-180,radius=0.7067]
    arc[start angle=0,end angle=-120,radius=0.7067] -- cycle;
}

\begin{scope}[shift={(0,0)}]
\node[font=\bfseries] at (0,2.05) {(a) Collapsed};
\draw[ball] (0,0) circle (1.45);
\toppatch
\bottompatch
\filldraw[fill=gray!30,fill opacity=0.58,draw=gray!75,line width=1pt]
    (0,0) -- (0.82,0.68) -- (-0.82,0.68) -- cycle;
\filldraw[fill=gray!30,fill opacity=0.58,draw=gray!75,line width=1pt]
    (0,0) -- (0.82,-0.68) -- (-0.82,-0.68) -- cycle;
\node[vertex,label=below:$c$] at (0,0) {};
\node[font=\scriptsize,anchor=west] at (0.86,0.46) {$p'$};
\node[font=\scriptsize,anchor=east] at (-0.86,0.46) {$p''$};
\node[font=\scriptsize,anchor=west] at (0.86,-0.46) {$q'$};
\node[font=\scriptsize,anchor=east] at (-0.86,-0.46) {$q''$};
\end{scope}

\draw[flow] (1.66,0) -- (2.20,0);

\begin{scope}[shift={(3.85,0)}]
\node[font=\bfseries] at (0,2.05) {(b) Duplicate};
\draw[ball] (0,0) circle (1.45);
\toppatch
\bottompatch
\draw[edgegray] (-0.82,0.68) -- (0.82,0.68);
\draw[edgegray] (-0.82,-0.68) -- (0.82,-0.68);
\node[vertex] at (-0.82,0.68) {};
\node[vertex] at (0.82,0.68) {};
\node[vertex] at (-0.82,-0.68) {};
\node[vertex] at (0.82,-0.68) {};
\node[font=\scriptsize,anchor=east] at (-0.86,0.46) {$p''$};
\node[font=\scriptsize,anchor=west] at (0.86,0.46) {$p'$};
\node[font=\scriptsize,anchor=east] at (-0.86,-0.46) {$q''$};
\node[font=\scriptsize,anchor=west] at (0.86,-0.46) {$q'$};
\node[vertexone] at (0,0.18) {};
\node[font=\scriptsize,anchor=east] at (-0.12,0.18) {$p$};
\node[vertexfive] at (0,-0.18) {};
\node[font=\scriptsize,anchor=west] at (0.12,-0.18) {$q$};
\node[font=\itshape\scriptsize,text=gray!75] at (0,-1.78)
    {$p$ and $q$ are coincident; offset only for display};
\end{scope}

\draw[flow] (5.50,0) -- (6.04,0);

\begin{scope}[shift={(7.70,0)}]
\node[font=\bfseries] at (0,2.05) {(c) Reconnect};
\draw[ball] (0,0) circle (1.45);
\toppatch
\bottompatch
\fill[orange!28] (0,0.18) -- (0.82,0.68) -- (-0.82,0.68) -- cycle;
\fill[blue!20] (0,-0.18) -- (0.82,-0.68) -- (-0.82,-0.68) -- cycle;
\draw[edgegray]  (0.82,0.68) -- (-0.82,0.68);
\draw[edgeone]   (0,0.18) -- (0.82,0.68);
\draw[edgethree] (-0.82,0.68) -- (0,0.18);
\draw[edgegray]  (0.82,-0.68) -- (-0.82,-0.68);
\draw[edgefive]  (0,-0.18) -- (0.82,-0.68);
\draw[edgesix]   (-0.82,-0.68) -- (0,-0.18);
\draw[edgegray]  (137:1.45) arc[start angle=137,end angle=43,radius=1.45];
\draw[edgegray]  (223:1.45) arc[start angle=223,end angle=317,radius=1.45];
\draw[edgeone]   (43:1.45) arc[start angle=60,end angle=180,radius=0.7067];
\draw[edgethree] (0,0.377) arc[start angle=0,end angle=120,radius=0.7067];
\draw[edgefive]  (317:1.45) arc[start angle=-60,end angle=-180,radius=0.7067];
\draw[edgesix]   (0,-0.377) arc[start angle=0,end angle=-120,radius=0.7067];
\node[vertexone] at (0,0.18) {};
\node[font=\scriptsize,anchor=east] at (-0.12,0.18) {$p$};
\node[circle,fill=edgeone,inner sep=1.65pt] at (0.82,0.68) {};
\node[font=\scriptsize,anchor=west] at (0.88,0.46) {$p'$};
\node[vertexthree] at (-0.82,0.68) {};
\node[font=\scriptsize,anchor=east] at (-0.88,0.46) {$p''$};
\node[vertexfive] at (0,-0.18) {};
\node[font=\scriptsize,anchor=west] at (0.12,-0.18) {$q$};
\node[circle,fill=edgefive,inner sep=1.65pt] at (0.82,-0.68) {};
\node[font=\scriptsize,anchor=west] at (0.88,-0.46) {$q'$};
\node[vertexsix] at (-0.82,-0.68) {};
\node[font=\scriptsize,anchor=east] at (-0.88,-0.46) {$q''$};
\node[font=\tiny,text=gray!75] at (0,1.66) {$a_0$};
\node[font=\tiny,text=gray!75] at (0,-1.66) {$b_0$};
\end{scope}
\end{tikzpicture}%
}}%
%
\begin{lrbox}{\cavityfigleftbox}%
\begin{minipage}[t]{0.29\linewidth}
\centering
\begin{tikzpicture}[
    baseline=(current bounding box.north),
    x=0.0877\linewidth, y=0.0877\linewidth,
    every node/.style={font=\small},
    retained/.style={draw=surfaceblue,line width=1.1pt,line join=round},
    discarded/.style={draw=rejectred,line width=0.8pt,line join=round,
                      dash pattern=on 2.2pt off 1.4pt},
    blob/.style={smooth cycle,tension=0.85},
]
\definecolor{proteinfill}{RGB}{222,224,228}
\definecolor{proteinrim}{RGB}{190,194,201}
\definecolor{proteinink}{RGB}{105,110,118}
\definecolor{surfaceblue}{RGB}{37,101,156}
\definecolor{rejectred}{RGB}{190,66,55}
\def\xmin{-5.6}\def\xmax{5.6}\def\ymin{-4.75}\def\ymax{4.6}

\def\protein{%
  (-4.55,-2.25)
  .. controls (-5.35,-0.55) and (-5.05,2.15) .. (-3.30,3.25)
  .. controls (-1.45,4.30) and (1.70,3.95) .. (3.55,2.80)
  .. controls (4.25,2.36) and (4.52,1.86) .. (4.61,1.52)   
  .. controls (4.66,1.40) and (4.62,1.33) .. (4.49,1.33)   
  .. controls (3.95,1.35) and (3.40,1.72) .. (2.56,1.91)
  .. controls (1.35,2.18) and (0.36,1.38) .. (0.10,0.22)
  .. controls (-0.16,-0.91) and (0.39,-1.66) .. (1.24,-1.78)
  .. controls (2.12,-1.91) and (2.65,-1.20) .. (2.63,-0.34)
  .. controls (2.61,0.24) and (2.70,0.66) .. (3.10,0.80)
  .. controls (3.52,0.95) and (4.02,0.70) .. (4.55,0.62)   
  .. controls (4.68,0.60) and (4.77,0.55) .. (4.77,0.40)   
  .. controls (4.96,-0.35) and (4.80,-1.83) .. (3.78,-2.83)
  .. controls (2.21,-4.20) and (-0.76,-4.30) .. (-2.92,-3.65)
  .. controls (-3.74,-3.39) and (-4.29,-2.90) .. cycle}
\def\cavityA{%
  (-2.95,0.72)
  .. controls (-3.22,1.42) and (-2.66,2.08) .. (-1.92,1.98)
  .. controls (-1.21,1.89) and (-0.96,1.19) .. (-1.29,0.58)
  .. controls (-1.62,-0.03) and (-2.65,-0.02) .. cycle}
\def\cavityB{%
  (-3.43,-2.14)
  .. controls (-3.58,-1.45) and (-3.08,-0.94) .. (-2.43,-1.04)
  .. controls (-1.76,-1.14) and (-1.40,-1.69) .. (-1.62,-2.30)
  .. controls (-1.85,-2.94) and (-2.72,-3.08) .. (-3.22,-2.65)
  .. controls (-3.35,-2.53) and (-3.41,-2.34) .. cycle}
\def\innerB{plot[blob] coordinates {
  (-2.92,-2.04) (-2.74,-1.66) (-2.34,-1.60) (-2.04,-1.90)
  (-2.14,-2.34) (-2.58,-2.46)}}
\def\ligand{plot[blob] coordinates {
  (0.64,-0.56) (0.84,-0.14) (1.24,-0.06) (1.58,-0.38)
  (1.44,-0.88) (0.98,-1.02)}}

\node[font=\bfseries,anchor=base] at (0,\ymax+0.75) {Internal cavity removal};

\begin{scope}
  \clip[rounded corners=3pt] (\xmin,\ymin) rectangle (\xmax,\ymax);
  \foreach \k in {-16,...,16}
    \draw[surfaceblue!28,line width=0.3pt]
      (-7,{-4.34+0.62*\k}) -- (7,{4.34+0.62*\k});
\end{scope}
\draw[gray!40,line width=0.4pt,rounded corners=3pt]
  (\xmin,\ymin) rectangle (\xmax,\ymax);

\fill[proteinfill] \protein;
\begin{scope}
  \clip \protein;
  \foreach \w in {8pt,6pt,4pt,2.5pt}{%
    \draw[proteinrim,line width=\w,opacity=0.22] \protein;
    \draw[proteinrim,line width=\w,opacity=0.22] \cavityA;
    \draw[proteinrim,line width=\w,opacity=0.22] \cavityB;}
\end{scope}

\fill[rejectred!6] \cavityA;
\fill[rejectred!6] \cavityB;
\fill[proteinfill] \innerB;
\fill[proteinfill] \ligand;

\draw[retained]  \protein;
\draw[retained]  \ligand;
\draw[discarded] \cavityA;
\draw[discarded] \cavityB;
\draw[discarded] \innerB;

\node[font=\footnotesize\itshape,text=surfaceblue,anchor=north west,
      fill=white,inner sep=1.5pt,rounded corners=1pt]
  at (\xmin+0.2,\ymax-0.2) {solvent};
\node[font=\footnotesize\itshape,text=proteinink] at (1.0,2.95) {protein};

\end{tikzpicture}
\end{minipage}%
\end{lrbox}%
\ifx\cavityfigrule\undefined\newlength{\cavityfigrule}\fi
\setlength{\cavityfigrule}{\dimexpr\ht\cavityfigrightbox+\dp\cavityfigrightbox\relax}%
\ifdim\dimexpr\ht\cavityfigleftbox+\dp\cavityfigleftbox\relax>\cavityfigrule
  \setlength{\cavityfigrule}{\dimexpr\ht\cavityfigleftbox+\dp\cavityfigleftbox\relax}%
\fi
\usebox\cavityfigleftbox\hfill
\raisebox{-\cavityfigrule}{\color{gray!55}\rule{0.4pt}{\cavityfigrule}}%
\hfill
\begin{minipage}[t]{0.67\linewidth}
\centering
\usebox\cavityfigrightbox
\end{minipage}

\caption{
{\bf AlphaSurf geometric construction.}
\textit{Left:} Protein (shaded area) and solvent-connected region (blue hatched region). Surfaces drawn in solid blue are retained; enclosed cavities, and any surface they contain (dashed red), are discarded. The open pocket on the right is connected to the solvent and is kept. \textit{Right:} Two disconnected patches (orange+blue) contributed by the atom/vertex $c$. We create one copy of $c$ for each patch and restore its connectivity based on the patch connectivity.
}
\label{fig:outer_layer_connectivity}
\label{fig:tufting_schematic}
\end{figure}

\paragraph{Tufting Construction.}
An atom is problematic when its sphere contributes more than one disconnected exposed patch to the boundary of the union of balls. Such patches correspond to distinct local surface sheets that are nevertheless represented by the same atom-centered vertex in the surface $\alpha$-complex. For every problematic atom, we create one coincident vertex copy per exposed patch, remove the original edges and faces incident to that atom, and reconstruct them from the cyclic adjacency of patches across their boundary arcs. Figure~\ref{fig:tufting_schematic} (right) illustrates this construction in 2D, and Algorithm~\ref{alg:tufting} gives the complete geometric construction.

\begin{algorithm}[H]
\caption{Tufting}
\label{alg:tufting}
\begin{algorithmic}[1]
\Require Surface $\alpha$-complex $\partial A=(V,E,F)$; boundary of the
union of balls $\partial U=(C,\mathcal A,P)$, represented by atom centers,
boundary arcs, and exposed patches
\Ensure Modified mesh $(\widetilde V,\widetilde E,\widetilde F)$
\Statex \textbf{Step 1: Find problematic atoms}
\State $M \gets \emptyset$
\ForAll{atoms $c$ on the surface}
    \If{$c$ is covered by more than one exposed patch}
        \State $M \gets M \cup \{c\}$
    \EndIf
\EndFor
\Statex \textbf{Step 2: Split each problematic atom}
\State $V_{\mathrm{new}} \gets \emptyset$
\ForAll{$c \in M$}
    \ForAll{exposed patches $p$ of $c$}
        \State Create one new vertex $p.v$ at the center $c$
        \State $V_{\mathrm{new}} \gets V_{\mathrm{new}} \cup \{p.v\}$
    \EndFor
\EndFor
\State $\widetilde V \gets (V \setminus M) \cup V_{\mathrm{new}}$
\State $\widetilde E \gets \{e \in E: e \text{ does not touch } M\}$
\State $\widetilde F \gets \{f \in F: f \text{ does not touch } M\}$
\Statex \textbf{Step 3: Reconnect the mesh}
\ForAll{$c \in M$}
    \ForAll{exposed patches $p$ of $c$}
        \ForAll{boundary arcs $a$ of $p$}
            \State $p' \gets$ patch on the other side of $a$
            \State $\widetilde E \gets \widetilde E \cup \{\{p.v,p'.v\}\}$
            \State $p'' \gets$ patch across the next boundary arc
            \State $\widetilde F \gets \widetilde F \cup
            \{\{p.v,p'.v,p''.v\}\}$
        \EndFor
    \EndFor
\EndFor
\State \Return $(\widetilde V,\widetilde E,\widetilde F)$
\end{algorithmic}
\end{algorithm}

\begin{figure}[H]
\centering
\begin{subfigure}[t]{0.48\linewidth}
    \centering
    \includegraphics[width=\linewidth]{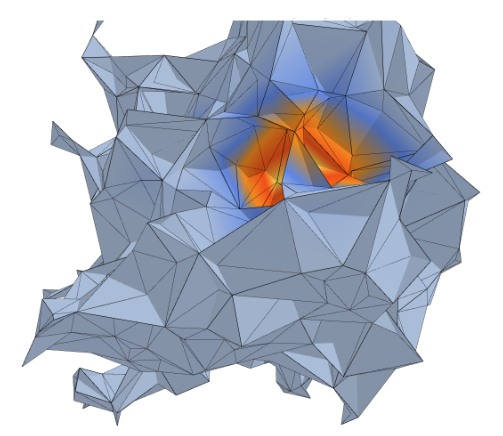}
    \caption{Merged (non-tufted) connectivity.}
\end{subfigure}
\hfill
\begin{subfigure}[t]{0.48\linewidth}
    \centering
    \includegraphics[width=\linewidth]{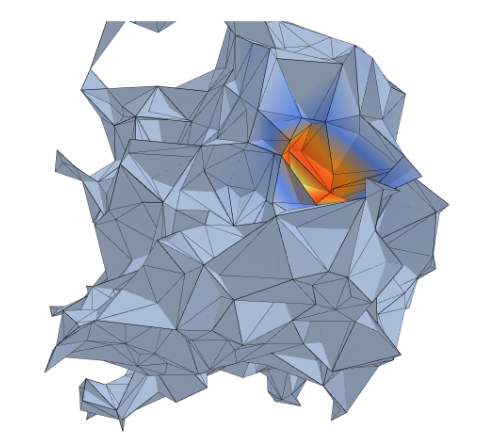}
    \caption{Tufted connectivity.}
\end{subfigure}
\caption{Heat diffusion on merged and tufted AlphaSurf connectivity. In the
merged mesh (left), the signal crosses between surface sheets through the shared vertex. In the tufted mesh (right), a Dirac signal placed on one vertex copy diffuses only within its associated local sheet.}
\label{fig:tufting_diffusion}
\end{figure}

Figure~\ref{fig:tufting_diffusion} illustrates the practical effect on a surface operator. Merging the coincident copies connects the local sheets and allows a signal initialized on one sheet to diffuse through their shared vertex. Tufting keeps the sheets combinatorially separate, so the signal stays on the selected sheet.

As seen in this figure, tufting a vertex prevents the heat from crossing the surface in a non-canonical way. Moreover, singular triangles that represent 4\textperthousand{} of the overall number of faces per protein become two faces in 95\% of cases after the tufting operation.

\section{Singular Edges}
\label{sup:sec:wires}
Singular edges  are edges of the boundary complex with no incident triangle. Since the cotan Laplacian only diffuses heat through triangles, singular edges artificially block diffusion, corresponding to defect 2.

For a singular edge joining atoms $i$ and $j$, let $\ell$ be its length and $\rho$ the radius of the circle where the spheres $S_i$ and $S_j$ intersect. Defect 2 can be handled thoroughly by locally triangulating a cylinder around the edge and wiring it back to the supporting vertices. We propose two simpler constructions below.

\paragraph{Triangle Construction.}
In our first construction, we expand a singular edge into a triangle by adding one vertex at distance $\rho$ from the edge's midpoint, in a direction perpendicular to it. This triangle, formed by the new vertex and the two endpoints of the edge, is then included in the Laplacian.

\paragraph{Graph Laplacian Construction.}
Inspired by the behavior of the Laplace--Beltrami operator on thin tubes \citep{exner2005convergence}, we model the surface around the edge as a cylinder of radius $\rho$ and length $\ell$. We add its stiffness $2\pi\rho/\ell$ between the two endpoints in $L$, and half its area, $\pi\rho\ell$, to each endpoint in $M$.

\begin{figure}[htb]
    \centering
    \includegraphics[width=0.8\linewidth]{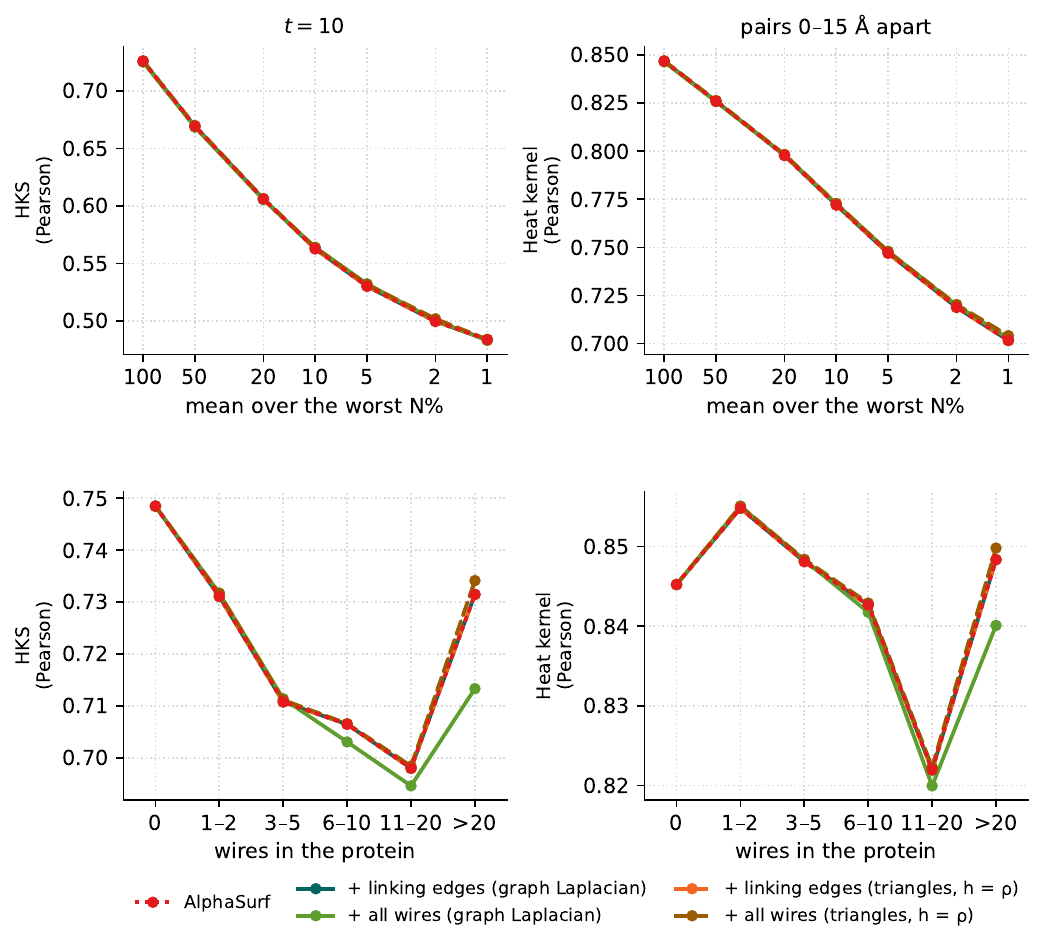}
    \caption{Heat diffusion at $t=10$ on AlphaSurf meshes when edges are added for each class of singular edges, relative to the full-resolution MSMS reference.}
    \label{sup:fig:singular_edges}
\end{figure}

We now aim to assess the impact of this fix on heat diffusion. We repeat the analysis presented in Figure \ref{fig:heat} by varying the method used to handle singular edges, and present our results in 
Figure~\ref{sup:fig:singular_edges}. Overall, adding these edges does not have a major impact on heat diffusion. Different strategies have similar results, with adding all singular edges via the graph Laplacian being the only detrimental case.

Singular edges can be sorted into three classes based on the triangles at their endpoints:
\begin{itemize}
    \item \textbf{Dangling}: only one endpoint is a vertex of a triangle.
    \item \textbf{Internal}: both endpoints are vertices of triangles in the same connected component of the triangle mesh.
    \item \textbf{Linking}: the endpoints are vertices of triangles in two different connected components.
\end{itemize}

As linking edges affect topology, we anticipate that they have a stronger impact on diffusion and propose a focused analysis below. 

\FloatBarrier

\subsection{Diffusion on Multi-Component Proteins}

\begin{figure}[htb]
    \centering
    \includegraphics[width=1\linewidth]{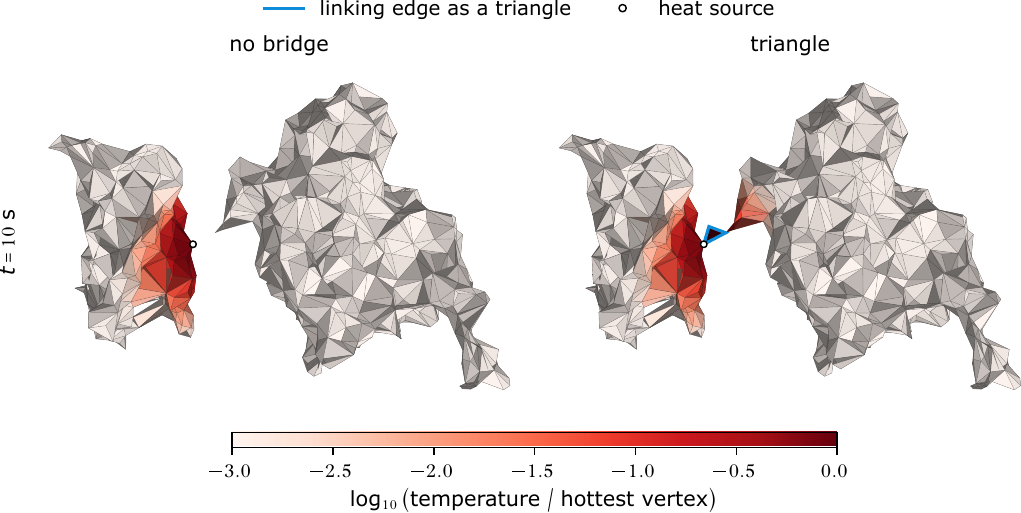}
    \caption{Heat diffusion across a linking edge on a protein whose triangle mesh is split into two components. A heat source is placed on one component. Without treatment, the heat stays on that component; with the triangle construction or the weighted graph Laplacian, it diffuses to the other.}
    \label{sup:fig:linking_diffusion}
\end{figure}

We now focus on the case of proteins containing linking edges. Figure~\ref{sup:fig:linking_diffusion} illustrates how a linking edge can prevent heat placed on one side from diffusing to the other component. It also shows how this problem is fixed by using our triangle construction. 

\begin{figure}[htb]
    \centering
    \includegraphics[width=0.8\linewidth]{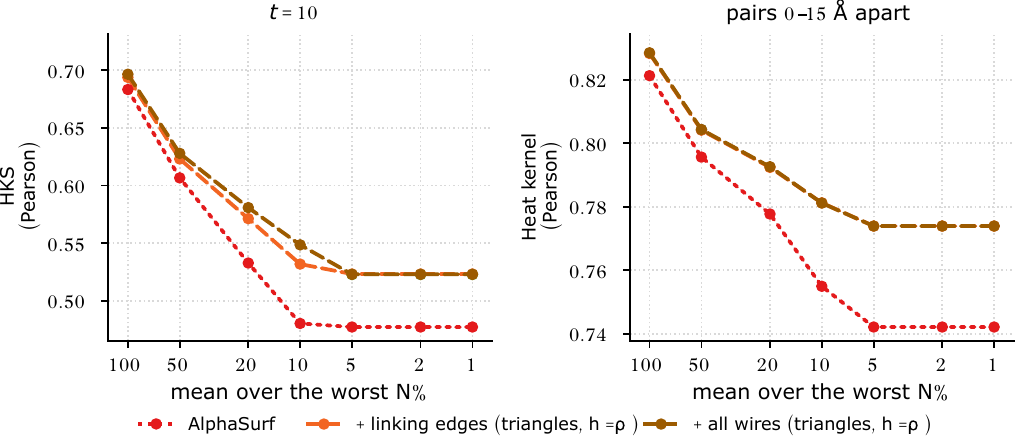}
    \caption{Heat diffusion at $t=10$ on AlphaSurf meshes when linking edges are added, relative to the full-resolution MSMS reference.}
    \label{sup:fig:linking_fixed}
\end{figure}

\newpage
Focusing on 16 proteins that include linking edges, we reproduce our analysis of the heat diffusion behavior, and report results in Figure \ref{sup:fig:linking_fixed}. In those cases, restoring the connectivity results in a strong increase in correlation with diffusion on triangulated meshes. Thus, in our algorithm, we expand only linking edges, using our triangle construction. 
\section{Visualizations of the Surfaces}

\subsection{Visualization of the \texorpdfstring{$\alpha$}{alpha}-Complex of a Molecule}

\begin{figure}[H]
    \centering
    \includegraphics[width=1\linewidth]{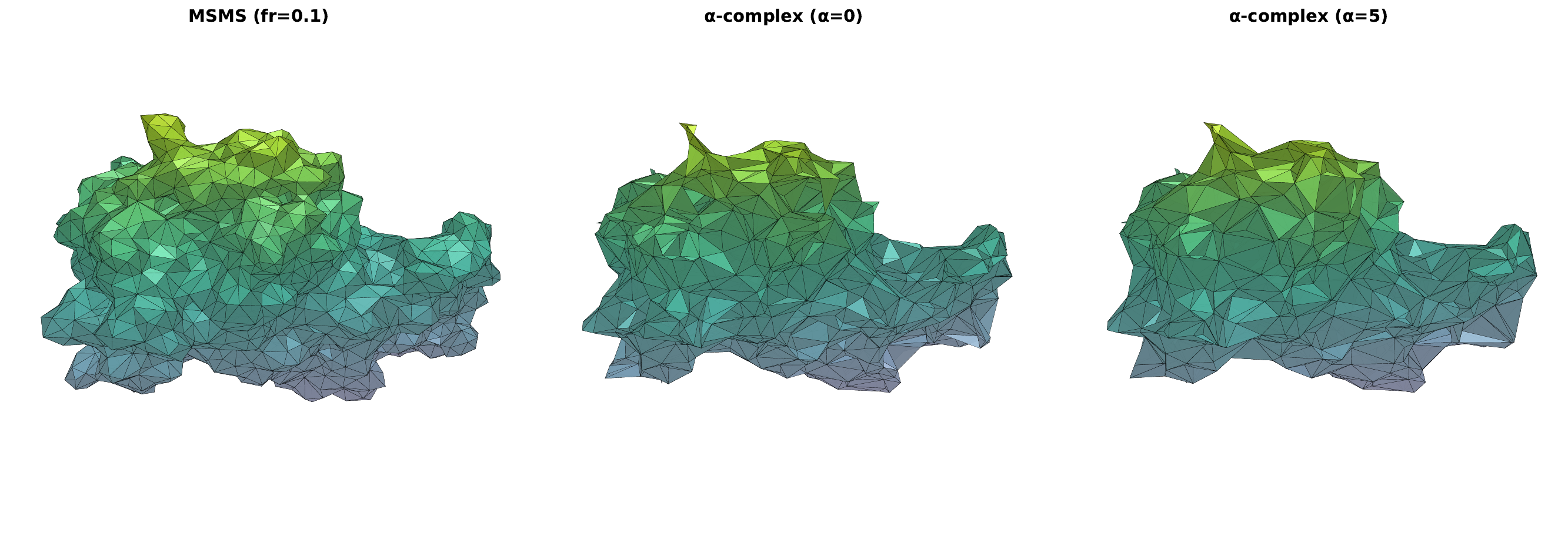}
    \caption{Geometric representations of the 1A27\_AB protein complex: a) MSMS coarsened mesh, b) $\alpha$-complex with $\alpha = 0$, and c) $\alpha$-complex with $\alpha = 5$.}
    \label{sup:fig:plots}
\end{figure}

Figure~\ref{sup:fig:plots} illustrates the boundary of the $\alpha$-complex of the 1A27\_AB protein complex for $\alpha = 0$ and $\alpha = 5$, alongside a coarsened MSMS mesh for reference.

\subsection{Visualization of the Different Meshing Techniques}
\label{sup:sec:meshes}

\begin{figure}[htb]
\centering
\includegraphics[width=0.9\linewidth]{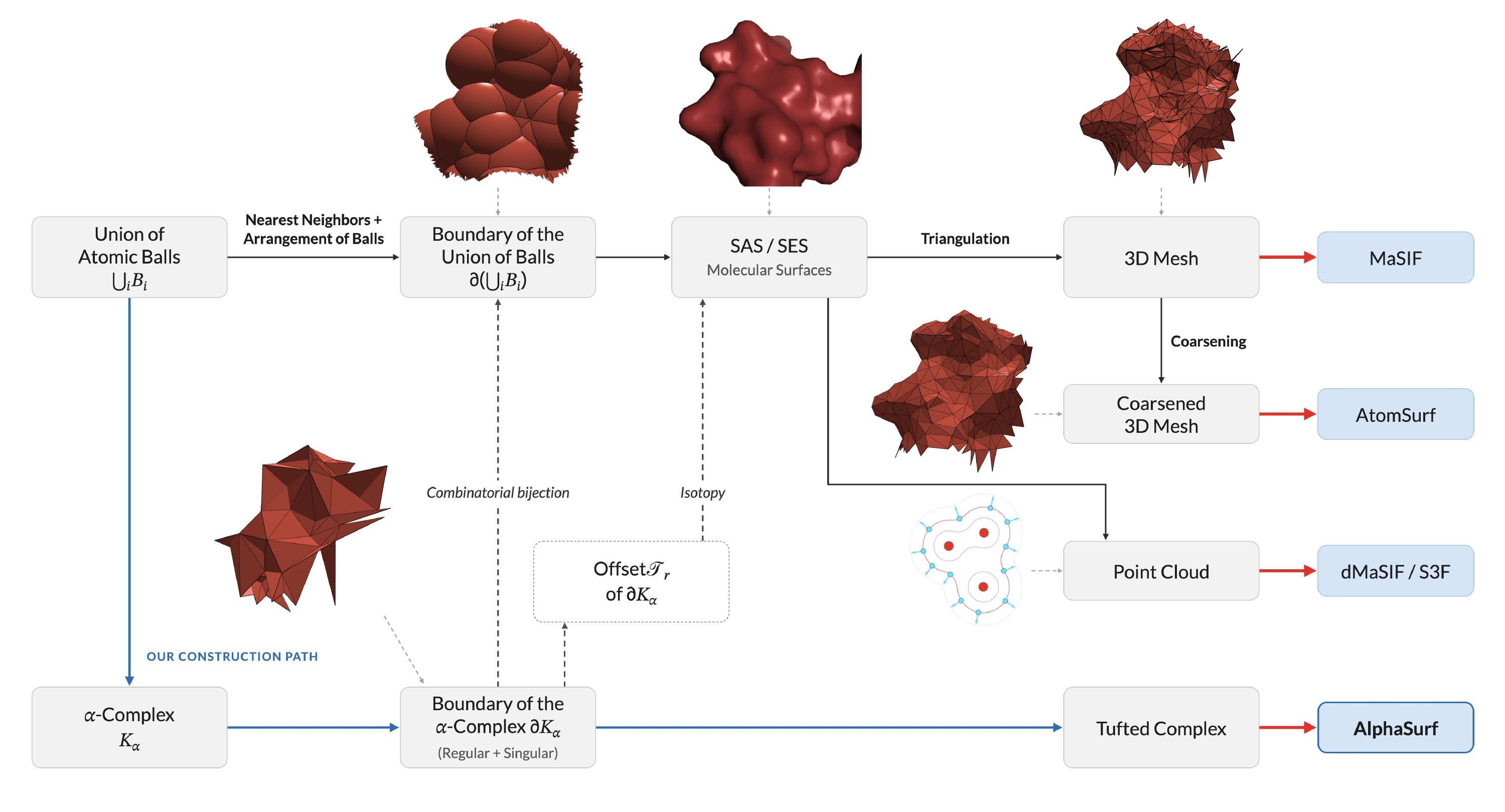}
    \caption{{\bf Comparison of the geometric representations used by MaSIF, dMaSIF, AtomSurf, and AlphaSurf.} MaSIF operates on a triangulated 3D mesh, AtomSurf uses a coarsened version of this mesh, and dMaSIF uses a point cloud.
AlphaSurf (blue path) uses a simplicial complex defined from the boundary of the $\alpha$-complex, which itself admits an offset isotopic to molecular surfaces (details in the main text).}
    \label{sup:fig:pipeline}
\end{figure}

Figure~\ref{sup:fig:pipeline} compares the geometric representations and pipelines of MaSIF, dMaSIF, AtomSurf, and AlphaSurf.

\begin{figure}[htb]
    \centering
    \includegraphics[width=0.9\linewidth]{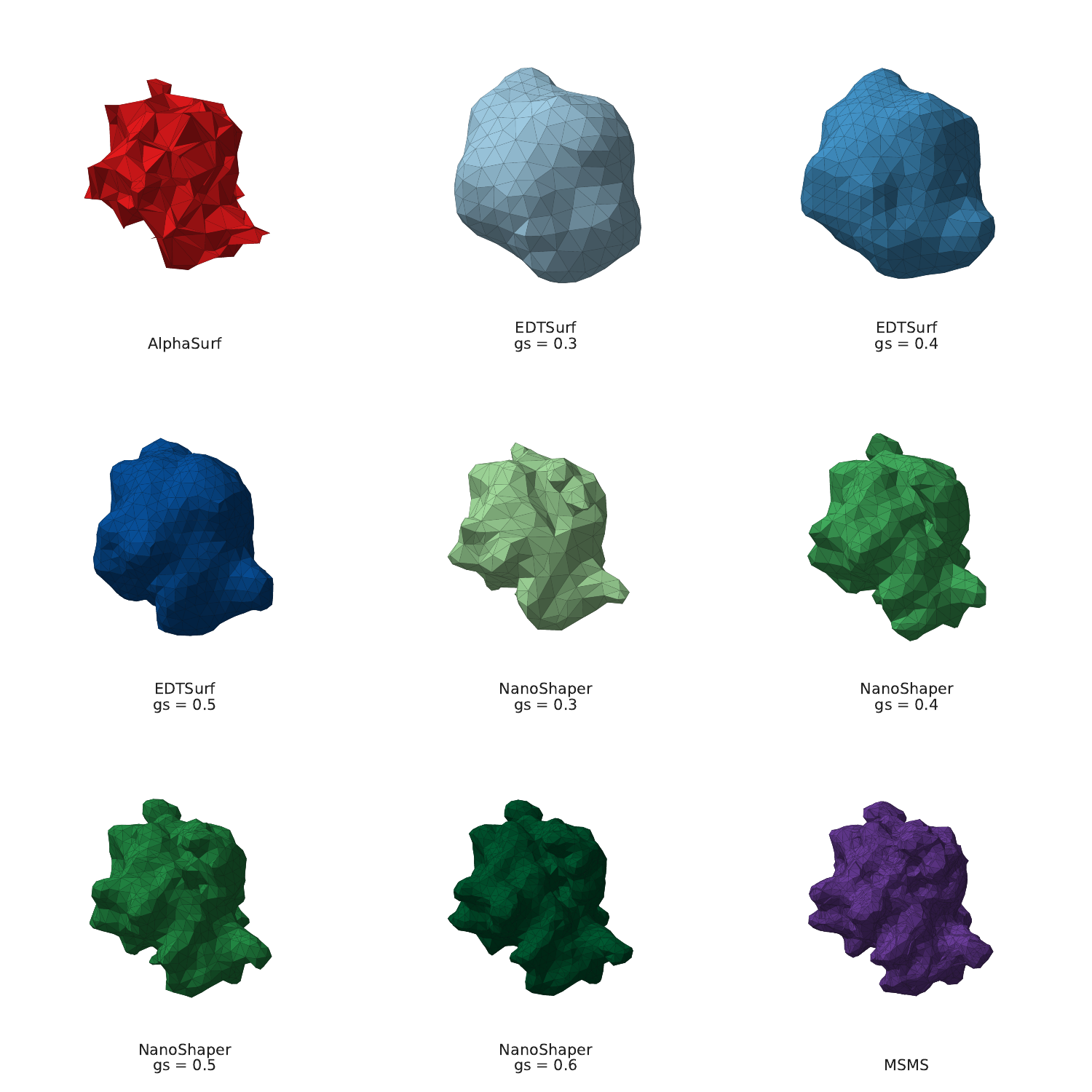}
    \caption{PDB 1A0N, chain B, from Pinder-Pair, visualized using different meshing methods.}
    \label{fig:meshesplot}
\end{figure}

Figure~\ref{fig:meshesplot} compares representative meshes produced by each method on a Pinder-Pair monomer. Taking MSMS as reference, NanoShaper stays visually close to it at all grid scales, whereas EDTSurf appears oversmoothed even at gs $=0.5$, losing fine topological features.

\FloatBarrier
\section{Data Filtering}

\subsection{PINDER Preprocessing and Connected-Component Filtering}
\label{sup:sec:pinder_filtering}

PINDER contains experimentally determined protein--protein complexes organized into sequence-based clusters. To reduce redundancy while retaining structural diversity, we construct our evaluation subset by randomly sampling systems from these clusters.

As a first filtering step, we discard PDB structures that are represented entirely at the residue level, contain only C$\alpha$ atoms, or have fewer than 4 atoms, which cannot bound a volume. Among the remaining structures, 5,810 out of 94,811 PINDER sides, approximately $6\%$, are split into multiple disconnected atom clouds, which may produce spurious additional components during surface generation. We do not discard these systems, but instead process them to extract the components forming the binding interface this yield  94,774 usable proteins.

For each system, we construct a 3~\AA{} atom-level neighborhood graph independently for each side and identify its connected components. We define the binding interface as all receptor--ligand heavy-atom pairs within 5~\AA{}. Component selection is then performed jointly across both sides: for every receptor--ligand component pair, we count the number of interface atom pairs it retains and select the pair maximizing this quantity. This procedure removes disconnected fragments while preserving the pair of components associated with the main binding interface.

\section{Hyperparameters}
\label{sup:sec:hyperparams}

Unless stated otherwise, all experiments use the same AtomSurf backbone: three 128-dimensional ProNet/GVP blocks coupled to DiffusionNet, with bidirectional graph-surface communication. Surface-generation methods and resolutions are varied independently. Only MaSIF-Ligand and S3F use ESM-2 650M embeddings as an additional residue-level input.

\paragraph{MaSIF-Ligand.}
\begin{itemize}
    \item \textbf{Data:} 1,972/238/489 pockets from 1,036/115/287
    proteins (train/val/test).
    \item \textbf{Patches:} radius 6~\AA{}, grown to $\geq$100 vertices.
    \item \textbf{Head/loss:} MLP $128\rightarrow128\rightarrow7$,
    dropout $0.25$, batch norm, SiLU; cross-entropy.
    \item \textbf{Optimization:} Adam, lr $10^{-4}$, ReduceLROnPlateau,
    300 epochs, batch 8, 8 workers.
    \item \textbf{Selection/seeds:} val balanced accuracy; seeds 2024,
    2025, 2026.
\end{itemize}

\paragraph{Pinder-Pair.}
\begin{itemize}
    \item \textbf{Data:} 42,220/1,958 train/val systems; test
    holo/apo/AF2 1,955/342/1,747, reduced to 1,835/309/1,582 (valid
    meshes for all methods).
    \item \textbf{Geometry:}  interface threshold of 5~\AA{} between residues for graph labels. Surface labels use 2.0~\AA{} between vertices of SES-based meshes (MSMS, EDTSurf, NanoShaper) and 3.8~\AA{} for AlphaSurf, whose vertices are atom centers; the latter was chosen to match the label rate of the SES meshes.
    \item \textbf{Head/loss:} graph + surface pair heads, MLP
    $256\rightarrow128\rightarrow1$ on concatenated partner embeddings,
    dropout $0.1$; focal loss ($\gamma=2$), equal graph/surface weights,
    10:1 surface neg:pos sampling. AUROC from graph head only.
    \item \textbf{Optimization:} Adam, lr $5\times10^{-4}$, cosine
    (3 warm-up epochs), 30 epochs, adaptive batching ($\leq$30,000
    atoms per batch), 20 workers.
    \item \textbf{Selection/seeds:} val AUROC; seeds 2024, 2025, 2026.
    \item \textbf{Augmentation:} independent random rotation of each protein during training, following DiffusionNet \citep{sharp2022diffusionnet}.
\end{itemize}

\paragraph{MISATO Binding-Site Prediction.}
\begin{itemize}
    \item \textbf{Data:} 13,765/1,595/1,612 complexes (train/val/test);
    C$\alpha$ positive if $\leq$10~\AA{} from a ligand atom.
    \item \textbf{Frames:} random MD frame (train), frame 0 (val/test);
    labels from reference frame.
    \item \textbf{Head/loss:} residue MLP $128\rightarrow128\rightarrow2$,
    ReLU, dropout $0.1$; unweighted two-class cross-entropy.
    \item \textbf{Optimization:} Adam, lr $10^{-3}$, ReduceLROnPlateau,
    200 epochs, batch 16, 16 workers.
    \item \textbf{Selection/seeds:} val AUPRC; seeds 2024, 2025, 2026.
\end{itemize}

\paragraph{Noising on the Fly.}
\begin{itemize}
    \item \textbf{Noise:} Gaussian noise on the input coordinates,
    training loader only.
    \item \textbf{Labels:} interface pairs recomputed from noised
    coordinates and vertices.
    \item \textbf{Evaluation:} clean val/test inputs.
    \item \textbf{Optimization:} as Pinder-Pair.
\end{itemize}

\paragraph{S3F Pretraining and ProteinGym.}
\begin{itemize}
    \item \textbf{Data:} 31,885 CATH v4.3 S40 domains; S3F seed-0 split
    $0.97/0.02/0.01$ (30,928/637/320 train/val/test).
    \item \textbf{Input/masking:} random crop at 250 residues; 15\%
    masking (80/10/10 mask/random/unchanged).
    \item \textbf{Model:} S3F architecture: frozen ESM-2 650M, GVP-GNN
    with $(256,16)$ node / $(64,1)$ edge dims, 5 structure + 5 surface
    GVP layers, dropout $0.1$, fusion over 20 nearest surface points.
    \item \textbf{Head/loss:} dropout + linear $256\rightarrow20$,
    dropout $0.5$; cross-entropy on masked positions.
    \item \textbf{Optimization:} Adam, lr $2\times10^{-4}$, 100 epochs,
    batch 8, no weight decay, no schedule.
    \item \textbf{Selection/seeds:} final epoch-100 checkpoint; seed 2024.
    \item \textbf{ProteinGym:} zero-shot, 217 DMS assays, one AF2
    structure per assay; ESM-2 fallback for sites with pLDDT $<$70 (as in
    S3F); Spearman averaged per UniProt, per function category, then
    across 5 categories.
\end{itemize}\section{Additional Results}

\subsection{Heat Kernel}
\label{app:heat}

\paragraph{Sample Points.}
We sample 1,000 vertices of the MSMS surface by farthest-point sampling and map each to its nearest vertex on every mesh.
A sample is dropped when its $\alpha$-complex vertex is duplicated by tufting, or when it lands on the same vertex as another sample on some mesh,
so that every mesh evaluates the kernel at the same distinct points. The heat kernel at fixed $t$ depends on metric scale \citep{atomsurf}. We therefore rescale each method's meshes by a single factor so that their mean area over the dataset matches that of the MSMS reference; relative sizes across proteins are preserved.

\begin{figure}[H]
    \centering
    \includegraphics[width=0.4\linewidth]{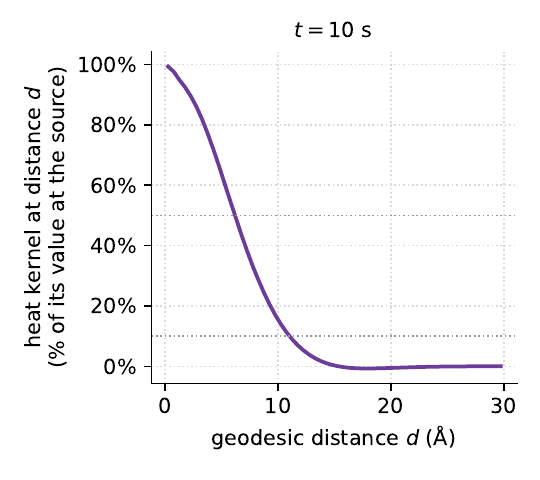}
    \caption{Heat kernel at $t=10$ against geodesic distance on the MSMS surface, relative to its value at the source, mean over 1,000 proteins.}
    \label{fig:kernel_profile}
\end{figure}

\paragraph{Distance Window.}
To choose the distance window, we measure how the heat kernel at $t=10$ decays with geodesic distance on the MSMS surface (Figure~\ref{fig:kernel_profile}).
For each pair of sampled points, $K_t(i,j)$ is divided by its value at the source and averaged over proteins per distance bin.
The kernel falls to 50\% at about 6~\AA{} and below 1\% beyond 15~\AA{}; we therefore compare pairs $0$ to $15$~\AA{} apart.

\subsection{Distributions}
\label{sup:sec:distribs}

\begin{figure}[H]
    \centering
    \includegraphics[width=0.9\linewidth]{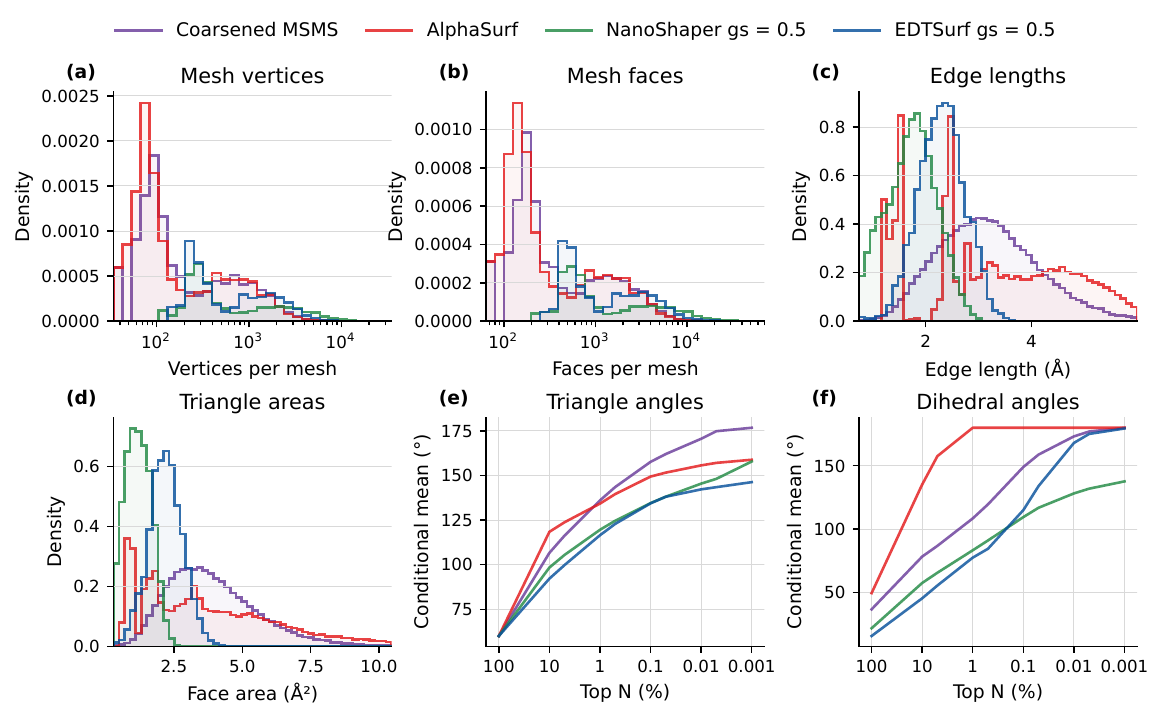}
    \caption{Distributions of mesh statistics across surface-generation methods.}
    \label{fig:distrib}
\end{figure}
Figure~\ref{fig:distrib} further compares the
geometry of the generated meshes. AlphaSurf produces relatively
small meshes, with vertex and face counts concentrated near the lower end
of the distributions, while retaining a long tail for larger proteins.
Compared with NanoShaper and EDTSurf, it exhibits broader edge-length and
triangle-area distributions.
Its triangle-angle distribution is broadly comparable to NanoShaper and EDTSurf, whereas its dihedral-angle tail is more pronounced, reaching
large angles earlier than all others. This might be explained by the very coarse mesh; coarsened MSMS does not suffer from this since its decimation minimizes dihedral angles. Overall,
AlphaSurf favors compact meshes at the cost of somewhat less regular
local triangulations.
\subsection{PINDER Surface Validity}
\label{sup:sec:pinderval}
\begin{figure}[H]
    \centering
    \includegraphics[width=0.6\linewidth]{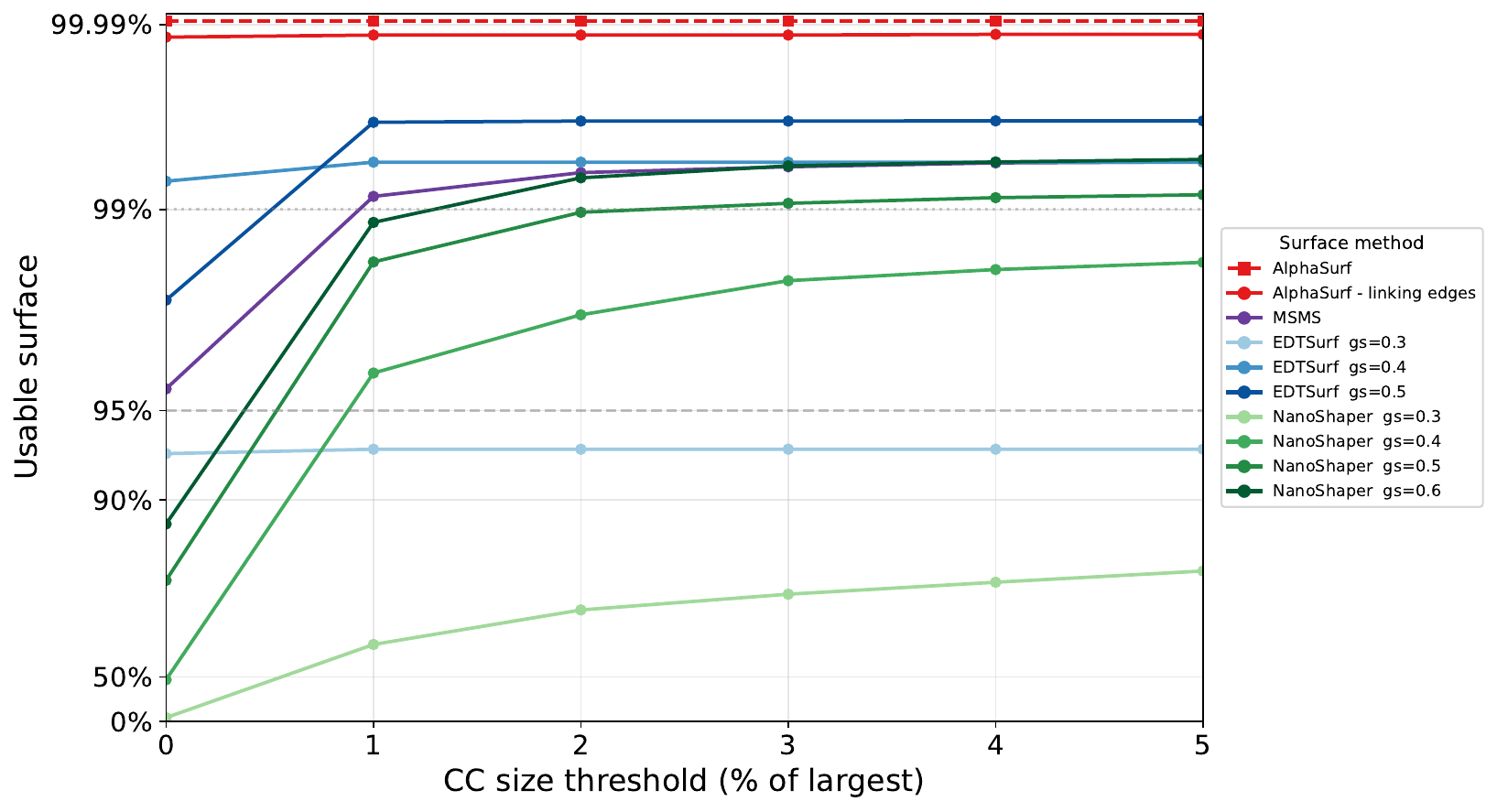}
    \caption{Percentage of PINDER proteins with a usable surface mesh as a function of the connected-component size threshold. Results are shown for AlphaSurf, MSMS, EDTSurf, and NanoShaper at the indicated grid scales.}
    \label{sup:fig:sweep_summary_ml}
\end{figure}
\subsection{MaSIF-Ligand Surface Validity}
\label{sup:sec:masif_ligand_validity}

We repeat the validity and fragmentation analysis from Section~\ref{sec:surface_validity} on the MaSIF-Ligand pockets. We use the same failure definition, connected-component criterion, and relative fragmentation threshold so that the behavior of each surface-generation method can be compared consistently across the two datasets.

\begin{figure}[H]
    \centering
    \includegraphics[width=1\linewidth]{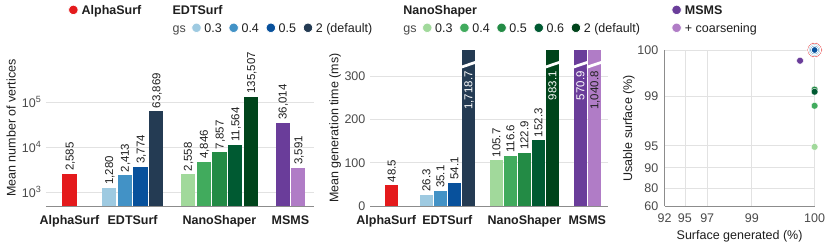}
    \caption{Efficiency, surface size, and usability of the different molecular surface-generation methods on the MaSIF-Ligand dataset.}
    \label{fig:PanelMasif}
\end{figure}

In this dataset, proteins are significantly larger; hence, all methods have more vertices and longer generation time. This makes uncoarsened NanoShaper and MSMS meshes even more prohibitive. Moreover, unlike the PINDER dataset, MaSIF-Ligand exclusively contains globular proteins. This explains the gap in validity, notably for EDTSurf, between the two datasets.
\subsection{Preprocessing Timings}
\label{sup:sec:preprocessing_timings}

To isolate the computational cost of each surface representation, we profile the preprocessing pipeline on our datasets. Proteins are processed sequentially using a single data-loading process and no additional worker processes. For triangulated representations, we separately measure the time required for surface generation, mesh processing and simplification, spectral-operator construction, and geometric-feature computation. Processing times are measured using an NVIDIA H100 GPU and its associated Intel Xeon Platinum 8468 CPU resources.

\begin{table*}[!htbp]
    \centering
    \caption{
        Average preprocessing time per MaSIF-Ligand protein (on the full protein, not the pocket-extracted mesh),
        broken down by pipeline stage. Times are reported in
        milliseconds.
    }
    \label{tab:surface_preprocessing_breakdown}

    \setlength{\tabcolsep}{4pt}
    \renewcommand{\arraystretch}{1.15}

    \resizebox{\textwidth}{!}{%
    \begin{tabular}{@{}lccccccc@{}}
        \toprule
        \textbf{Pipeline stage}
        & \textbf{AlphaSurf}
        & \multicolumn{3}{c}{\textbf{EDTSurf}}
        & \multicolumn{2}{c}{\textbf{NanoShaper}}
        & \textbf{Coarsened MSMS} \\
        \cmidrule(lr){3-5}
        \cmidrule(lr){6-7}

        \textbf{Grid scale}
        & --
        & 0.3
        & 0.4
        & 0.5
        & 0.4
        & 0.5
        & -- \\
        \midrule

        Surface / point-cloud generation
        & $48.5 \pm 38.4$
        & $26.3 \pm 44.2$
        & $35.1 \pm 21.9$
        & $54.1 \pm 36.2$
        & $116.6 \pm 86.1$
        & $122.9 \pm 91.2$
        & $570.9 \pm 583.1$ \\

        Mesh processing and simplification
        & $25.1 \pm 26.1$
        & $14.3 \pm 20.4$
        & $25.0 \pm 23.7$
        & $39.7 \pm 36.0$
        & $51.7 \pm 47.2$
        & $83.1 \pm 71.4$
        & $469.9 \pm 397.9$ \\

        Spectral-operator construction
        & $391.2 \pm 254.8$
        & $189.5 \pm 106.6$
        & $361.5 \pm 209.8$
        & $564.4 \pm 331.6$
        & $705.9 \pm 514.9$
        & $1154.2 \pm 911.0$
        & $503.6 \pm 339.9$ \\

        Geometric-feature computation
        & $60.5 \pm 43.8$
        & $25.5 \pm 13.8$
        & $48.5 \pm 28.0$
        & $77.9 \pm 45.8$
        & $107.9 \pm 73.2$
        & $170.7 \pm 115.3$
        & $78.6 \pm 76.7$ \\

        \midrule
        \textbf{Total preprocessing}
        & $\mathbf{525.3}$
        & $\mathbf{255.6}$
        & $\mathbf{470.1}$
        & $\mathbf{736.1}$
        & $\mathbf{982.1}$
        & $\mathbf{1530.9}$
        & $\mathbf{1623.0}$ \\
        \bottomrule
    \end{tabular}%
    }
\end{table*}

\begin{table}[!htbp]
    \centering
    \caption{
        Average preprocessing time per PINDER protein, broken down by
        pipeline stage. Times are reported in milliseconds.
    }
    \label{tab:pinder_preprocessing_breakdown}

    \resizebox{\columnwidth}{!}{%
    \begin{tabular}{lccccccc}
        \toprule
        \textbf{Pipeline stage}
        & \textbf{AlphaSurf}
        & \multicolumn{3}{c}{\textbf{EDTSurf}}
        & \multicolumn{2}{c}{\textbf{NanoShaper}}
        & \textbf{Coarsened MSMS} \\
        \cmidrule(lr){3-5}
        \cmidrule(lr){6-7}

        \textbf{Grid scale}
        & --
        & 0.3
        & 0.4
        & 0.5
        & 0.4
        & 0.5
        & -- \\
        \midrule

        Surface / point-cloud generation
        & $27.1 \pm 34.2$
        & $22.9 \pm 25.7$
        & $29.0 \pm 30.8$
        & $48.3 \pm 56.8$
        & $70.9 \pm 446.4$
        & $78.0 \pm 100.9$
        & $122.0 \pm 175.2$ \\

        Mesh processing and simplification
        & $12.4 \pm 18.8$
        & $8.9 \pm 12.8$
        & $12.9 \pm 16.8$
        & $23.6 \pm 28.6$
        & $26.3 \pm 34.1$
        & $39.4 \pm 48.9$
        & $136.0 \pm 151.6$ \\

        Spectral-operator construction
        & $184.6 \pm 188.1$
        & $127.6 \pm 97.5$
        & $185.0 \pm 163.8$
        & $343.2 \pm 312.5$
        & $375.5 \pm 405.2$
        & $552.8 \pm 584.9$
        & $192.7 \pm 192.4$ \\

        Geometric-feature computation
        & $28.5 \pm 32.5$
        & $16.7 \pm 13.4$
        & $24.8 \pm 22.5$
        & $47.9 \pm 42.7$
        & $56.8 \pm 60.0$
        & $81.1 \pm 83.6$
        & $28.5 \pm 29.3$ \\

        \midrule
        \textbf{Total preprocessing}
        & $\mathbf{252.6}$
        & $\mathbf{176.1}$
        & $\mathbf{251.7}$
        & $\mathbf{463.0}$
        & $\mathbf{529.5}$
        & $\mathbf{751.3}$
        & $\mathbf{479.2}$ \\
        \bottomrule
    \end{tabular}%
    }
\end{table}

\subsection{Forward--Backward Timings}
\label{sup:sec:forward_backward_timings}
In addition to preprocessing cost, we measure the forward--backward pass time for each surface representation. Timings are recorded during training on a single NVIDIA H100 GPU, averaged per protein over the full epoch, and reported separately for the MaSIF-Ligand and PINDER datasets. These are then used for the on-the-fly vertical lines in Figure~\ref{fig:masif_pinder_performance_throughput}.

\begin{table}[!htbp]
    \centering
    \caption{Forward--backward training time per MaSIF-Ligand protein.}
    \label{tab:masif_forward_backward_timing}

    \setlength{\tabcolsep}{4pt}
    \renewcommand{\arraystretch}{1.15}

    {%
    \begin{tabular}{@{}lccccc@{}}
        \toprule
        \textbf{Measurement}
        & \textbf{AlphaSurf}
        & \multicolumn{2}{c}{\textbf{EDTSurf}}
        & \textbf{NanoShaper}
        & \textbf{Coarsened MSMS} \\
        \cmidrule(lr){3-4}

        \textbf{Grid scale}
        & --
        & 0.3
        & 0.4
        & 0.4
        & -- \\
        \midrule

        \textbf{Time per protein (s)}
        & 0.0299
        & 0.0308
        & 0.0328
        & 0.0316
        & 0.0299 \\

        \midrule
        \textbf{Mean}
        & \multicolumn{5}{c}{\textbf{0.0310}} \\

        \bottomrule
    \end{tabular}%
    }
\end{table}
\begin{table}[!htbp]
    \centering
    \caption{Forward--backward training time per PINDER protein.}
    \label{tab:pinder_forward_backward_timing}

    \setlength{\tabcolsep}{3.5pt}
    \renewcommand{\arraystretch}{1.15}

    {%
    \begin{tabular}{@{}lccccccc@{}}
        \toprule
        \textbf{Measurement}
        & \textbf{AlphaSurf}
        & \multicolumn{3}{c}{\textbf{EDTSurf}}
        & \multicolumn{2}{c}{\textbf{NanoShaper}}
        & \textbf{Coarsened MSMS} \\
        \cmidrule(lr){3-5}
        \cmidrule(lr){6-7}

        \textbf{Grid scale}
        & --
        & 0.3
        & 0.4
        & 0.5
        & 0.4
        & 0.5
        & -- \\
        \midrule

        \textbf{Time per protein (s)}
        & 0.0253
        & 0.0235
        & 0.0251
        & 0.0269
        & 0.0254
        & 0.0280
        & 0.0241 \\

        \midrule
        \textbf{Mean}
        & \multicolumn{7}{c}{\textbf{0.0255}} \\

        \bottomrule
    \end{tabular}%
    }
\end{table}

\newpage

\subsection{Mesh Ablations}
\label{sup:sec:tufting-ablation}

We evaluate the impact of tufting and adding linking edges on the benchmarks.
\paragraph{Pinder-Pair.}
Table~\ref{tab:tufting_ablation} reports the ablation on Pinder-Pair. Surface tufting has a mixed impact on Pinder-Pair: it improves AUROC by $+0.15$ points on Holo and $+0.24$ points on AF2, but costs $0.27$ points on Apo. Moreover, we see that adding linking edges does not have a significant impact on performance; note that there are no linking edges in the test set.
\begin{table}[H]
    \centering
    \begin{tabular}{lccc}
        \toprule
        & Holo & Apo & AF2 \\
        \midrule
        No tufting              & $92.93 \pm 0.10\%$ & $\boldsymbol{87.14 \pm 0.21\%}$ & $86.59 \pm 0.16\%$ \\
        Tufting                 & $\boldsymbol{93.08 \pm 0.03\%}$ & $86.87 \pm 0.06\%$ & $86.83 \pm 0.06\%$ \\
        Tufting + linking edges & $93.01 \pm 0.08\%$ & $86.89 \pm 0.05\%$ & $\boldsymbol{86.85 \pm 0.12\%}$ \\
        \bottomrule
    \end{tabular}
    \caption{Pinder-Pair AUROC with and without surface tufting, and with a weighted triangle Laplacian on the linking edges.}
    \label{tab:tufting_ablation}
\end{table}

\paragraph{MISATO Binding-Site Prediction.}
Table~\ref{tab:misato_random_tufting_first} reports the ablation on MISATO. On MISATO, surface tufting yields a consistent and significant improvement in
binding-site prediction, with gains across all three metrics that exceed one standard
deviation of the untufted baseline on F1 and AUPRC.
\begin{table}[H]
    \centering
    \small
    \begin{tabular}{llccc}
        \toprule
        \textbf{Training} & \textbf{Tufting} & \textbf{F1} & \textbf{AUROC} & \textbf{AUPRC} \\
        \midrule
        \multirow{2}{*}{Holo conformations}
            & No  & $50.7 \pm 0.2\%$ & $87.2 \pm 0.6\%$ & $49.8 \pm 0.1\%$ \\
            & Yes & $\boldsymbol{51.6 \pm 0.6\%}$ & $\boldsymbol{87.4 \pm 0.5\%}$ & $\boldsymbol{51.3 \pm 0.6\%}$ \\
        \midrule
        \multirow{2}{*}{Random frames}
            & No  & $52.4 \pm 0.2\%$ & $87.6 \pm 0.1\%$ & $52.8 \pm 0.3\%$ \\
            & Yes & $\boldsymbol{53.8 \pm 0.2\%}$ & $\boldsymbol{87.8 \pm 0.2\%}$ & $\boldsymbol{55.0 \pm 0.5\%}$ \\
        \bottomrule
    \end{tabular}
    \caption{MISATO binding-site prediction with AlphaSurf meshes, with and without tufting. Rows with tufting correspond to the AlphaSurf rows of Table~\ref{tab:misato_frame_sampling}.}
    \label{tab:misato_random_tufting_first}
\end{table}

\end{document}